\documentclass[a4paper,fleqn]{cas-sc}

\usepackage[numbers]{natbib}
\usepackage{nomencl} 
\usepackage{framed} 
\usepackage{longtable}
\usepackage{subcaption}
\usepackage{tabularx}
\usepackage{multicol} 
\usepackage{pdflscape}
\usepackage{caption}
\usepackage{hyperref}       
\usepackage{orcidlink}      
\usepackage{listings}

\makenomenclature
\def\tsc#1{\csdef{#1}{\textsc{\lowercase{#1}}\xspace}}
\tsc{WGM}
\tsc{QE}

\begin{document}
\let\WriteBookmarks\relax
\def\floatpagepagefraction{1}
\def\textpagefraction{.001}

\shorttitle{Bibliometric Analysis of ADRC (2001--2025)}    

\shortauthors{R. Madonski, K. Łakomy}  

\title [mode = title]{Bibliometric Analysis of Active Disturbance Rejection Control (ADRC)}  



%

\author[1]{Rafal~Madonski}[orcid=0000-0002-1798-0717]

\cormark[1]




\credit{Conceptualization, Methodology, Investigation, Writing - Original Draft}

\affiliation[1]{organization={Silesian University of Technology},
            addressline={ul. Akademicka 16}, 
            city={Gliwice},
            postcode={44-100}, 
            country={Poland}}

\author[2]{Krzysztof~Łakomy}[orcid=0000-0001-8088-2979]




\credit{Conceptualization, Methodology, Investigation, Writing - Review \& Editing, Data Curation, Software}

\affiliation[2]{organization={Independent Researcher},
            city={Poznan},
            country={Poland}}

\cortext[1]{Corresponding author (rmadonski@polsl.pl)}



\begin{abstract}
    This study examines the development of active disturbance rejection control (ADRC) research and considers what its changing research focus may signal for technology foresight. It analyzes 7,737 deduplicated English-language journal articles and conference papers indexed in Scopus and published between 2001 and 2025. The analysis combines publication and citation indicators with science mapping to trace the field's growth, influential contributions, geographic and institutional participation, collaboration patterns, and changes in author-keyword frequencies over time. The results show a marked expansion and diversification of ADRC research, with a shift from foundational contributions toward a broader range of engineering applications. Recent keyword trends point to increased attention to linear ADRC, permanent-magnet synchronous motors, and model predictive control, alongside continued development across application areas that include energy-related engineering. These patterns provide a structured account of how research on this control technology is evolving and identify themes that may warrant closer technical and application-level assessment. The study therefore offers an evidence base for horizon scanning and for framing future research priorities.
\end{abstract}




\maketitle

  \nomenclature{ADRC}{active disturbance rejection control}
  \nomenclature{ASJC}{All Science Journal Classification (Scopus subject areas)}
  \nomenclature{CAGR}{compound annual growth rate of publications}
  \nomenclature{CC}{collaboration coefficient, $1 - \overline{1/n_\mathrm{authors}}$}
  \nomenclature{CCP}{citations per cited publication, TC/NCP}
  \nomenclature{CI}{collaboration index, authors of multi-authored documents / multi-authored documents}
  \nomenclature{CY}{citations per year}
  \nomenclature{CPP}{citations per publication, TC/TP}
  \nomenclature{ESO}{extended state observer}
  \nomenclature{GCS}{global citation score (Scopus \emph{Cited by} count at export)}
  \nomenclature{$g$-index}{largest $g$ such that the top $g$ publications have at least $g^2$ citations in total}
  \nomenclature{$h$-index}{largest $h$ such that $h$ publications have at least $h$ citations each}
  \nomenclature{i10 / i100}{number of publications with at least 10 / 100 citations}
  \nomenclature{LCS}{local citation score (citations from other documents in the corpus)}
  \nomenclature{MCP}{multiple-country publications (internationally co-authored)}
  \nomenclature{NAY}{number of active years}
  \nomenclature{NCP}{number of cited publications}
  \nomenclature{PAY}{productivity per active year, TP/NAY}
  \nomenclature{PCP}{proportion of cited publications, NCP/TP}
  \nomenclature{PID}{proportional integrat derivative}
  \nomenclature{PMSM}{permanent magnet synchronous motor}
  \nomenclature{SCP}{single-country publications}
  \nomenclature{TC}{total citations}
  \nomenclature{TP}{total publications (full counting)}
  \nomenclature{TP\textsubscript{frac}}{total publications under fractional counting, $\sum 1/n$}
  \nomenclature{$n$}{number of co-authors, distinct institutions, or distinct countries per publication} 
  \nomenclature{Ref.}{Bibliographic citation identifying the full reference-list entry for a document}
\begin{table*}[!h]
  \phantomsection\label{tab:nomenclature}
  \begin{framed}
    \printnomenclature
  \end{framed}
\end{table*}

\section{Introduction}

Achieving reliable feedback control in the presence of uncertain dynamics and external disturbances remains a central challenge in control engineering. Active disturbance rejection control (ADRC) addresses this challenge by treating unmodeled dynamics and external disturbances as a combined \emph{total disturbance}, estimating it online with an extended state observer, and compensating for its estimated effect in the control law~\cite{gao2014centrality}. By reducing reliance on a detailed plant model while retaining a relatively accessible design and tuning framework, ADRC has attracted theoretical research and implementation across diverse engineering applications~\cite{adrcbook}.

Jingqing Han's foundational work, developed across several Chinese-language articles and later summarized in a book~\cite{han2008active}, preceded ADRC's wider international visibility through English-language publications in the early 2000s~\cite{gao2001cdc}. 
Subsequent work developed its design and tuning framework, including bandwidth-based parameterization~\cite{gao2003scaling}, and introduced ADRC to a broader control audience~\cite{hanTIE}. In 2006, Zhiqiang Gao described ADRC as a potential paradigm shift in feedback control system design~\cite{paradigm}. This description raises a broader question about the development and reach of ADRC. Publication growth and citation activity alone cannot establish that a paradigm has shifted; a field-level account can, however, document the literature’s development, its citation foundations, and its changing research directions.

Existing reviews of ADRC have examined its theoretical foundations, observer and controller structures, tuning methods, and applications in particular engineering domains. Table~\ref{tab:ADRC_review_comparison} compares selected reviews with the present study in terms of scope, coverage period, data sources, and synthesis methods. The comparison shows that these works primarily provide technical syntheses focused on a particular topic or application area\footnote{Broader reviews of observer design and disturbance-observer-based control are not treated as direct comparators because their primary scope extends beyond ADRC, even when they discuss related concepts such as the extended state observer~\cite{RadkeAcc,madonski2015,reviewRobot2023,chen2015disturbance,35thTIE}.}. 

\clearpage
\begin{landscape}
\begingroup
    \scriptsize
    \setlength{\tabcolsep}{3pt}
    \renewcommand{\arraystretch}{1.05}

    \captionsetup{font=small}
    \captionof{table}{Comparison of selected ADRC reviews
                     and the present bibliometric study.}
    \label{tab:ADRC_review_comparison}

    \rowcolors{2}{white}{gray!10}
    \noindent
    \begin{tabularx}{\linewidth}{@{}
        >{\raggedright\arraybackslash}p{0.9cm}
        >{\hsize=1.00\hsize\linewidth=\hsize
          \raggedright\arraybackslash}X
        >{\hsize=0.65\hsize\linewidth=\hsize
          \raggedright\arraybackslash}X
        >{\hsize=1.05\hsize\linewidth=\hsize
          \raggedright\arraybackslash}X
        >{\hsize=1.30\hsize\linewidth=\hsize
          \raggedright\arraybackslash}X
    @{}}
        \hline
        \textbf{Ref.} &
        \textbf{Topic and scope} &
        \textbf{Coverage} &
        \textbf{Source and synthesis} &
        \textbf{Added value of the present study} \\
        \hline

        \cite{huang2014} &
        ADRC methodology, the total-disturbance concept, and progress in theoretical analysis. &
        Through 2013; no bounded corpus period stated. &
        Theoretical and narrative review of methodology and analytical results; no field-wide bibliometric mapping reported. &
        Maps field development across 2001--2025, including publication and citation patterns, contributors, collaboration, and themes, rather than focusing on methodology and theory. \\
        
        \cite{GuoZhao2015} &
        Theoretical foundations of ADRC, organized around the tracking differentiator, extended state observer, and observer-based feedback. &
        Historical and theoretical development through 2015; no formal start date stated. &
        Conceptual and technical synthesis of ADRC’s origins, principles, development, limitations, and open problems. &
        Quantifies the research field’s development and maps its intellectual and collaborative structure, beyond explaining ADRC’s theoretical foundations. \\
        
        \cite{FengGuo2017} &
        Theoretical results on ADRC, including its principles and analytical development. &
        Through 2017; no bounded corpus period stated. &
        Theoretical narrative review; no database-defined corpus or science-mapping analysis reported. &
        Provides a quantitative account of the broader ADRC literature through 2025, including its publication, citation, and thematic development. \\
        
        \cite{GuoBachaAlamir2017} &
        ADRC-based control designs for permanent-magnet synchronous motor (PMSM) systems, including position, speed, and current control. &
        Through 2017; no explicit search window stated. &
        Application-focused technical review, with illustrative simulations. &
        Places PMSM research within the wider field and compares it with other application areas, contributors, and research themes. \\
        
        \cite{WuEtAl2020} &
        Theoretical developments for finite- and infinite-dimensional uncertain systems, including PDE-based and stochastic settings. &
        Through 2020; no bounded corpus period stated. &
        Theoretical review organized by system class, with discussion of frameworks and open problems. &
        Adds field-level publication, citation, collaboration, and keyword mapping beyond the paper’s theory-centered scope. \\
        
        \cite{ZhangEtAl2021ESO} &
        Modified extended state observers for general uncertain systems, including Kalman-type extensions, time delay, and measurement biases. &
        Through 2021; no bounded corpus period stated. &
        Methodological and theoretical overview with illustrative simulations; no bibliometric analysis reported. &
        Situates observer-focused research within the wider ADRC field and maps its publication, citation, collaboration, and thematic development across 2001--2025, rather than synthesizing ESO design and theory. \\
        
        \cite{FarehEtAl2021} &
        ADRC structures and implementations for robotic systems; structural features and computational complexity. &
        Literature available through 2021; no explicit start date stated. &
        Technical narrative review, including an illustrative robotic-arm example. &
        Shows how robotics fits within the broader ADRC landscape and adds longitudinal and cross-domain context. \\
        
        \cite{SuEtAl2023Power} &
        ADRC fundamentals, tuning methods, and practical applications in power-generation systems. &
        Literature available through 2023; no bounded search period stated. &
        Thematic technical review of fundamentals, tuning, applications, and implementation issues. &
        Quantifies the position and temporal development of power-generation research alongside other ADRC themes and applications. \\
        
        \cite{LiEtAl2023Piezo} &
        ADRC for piezoelectric smart structures, including disturbance characterization, estimation, attenuation, and improvement methods. &
        Literature available through 2023; no explicit search window stated. &
        Application-specific technical review and synthesis of control approaches. &
        Connects this specialized application area to the broader field’s intellectual, geographic, collaborative, and thematic structure. \\
        
        \cite{KhadraouiEtAl2024UAV} &
        ADRC methods and variants for UAV control tasks, including attitude, stability, trajectory, obstacle avoidance, take-off, and landing. &
        Literature available through 2024; no explicit start date stated. &
        The authors report a comprehensive literature search and synthesize studies by UAV application and control task. &
        Adds a corpus-wide quantitative view of ADRC activity and places UAV research in relation to other application areas and themes. \\
        
        \cite{LiuEtAl2025Servo} &
        ADRC for electro-mechanical actuation servo drives, particularly PMSM-based systems in aviation. &
        Literature available through 2025; no bounded search period stated. &
        Technical application review of the servo-drive literature. &
        Moves from a single application area to a longitudinal map of the broader ADRC publication and citation landscape. \\
        
        \cite{TuEtAl2025Agriculture} &
        ADRC in agricultural cybernetics, including conventional ADRC and its integration with other technologies; commercial applications are excluded. &
        Review published in 2025; no explicit inclusion period stated. &
        The authors report searches of CNKI, PubMed, ScienceDirect, and Web of Science using ADRC- and agriculture-related terms; synthesis is application-focused. &
        Adds comparative indicators and science mapping across the broader ADRC corpus, rather than a single sector. \\
        
        \cite{KadriEtAl2026Tuning} &
        Traditional and AI-based ADRC parameter-tuning methods. &
        Period 1990--2024, as stated by the authors. &
        Survey of tuning approaches based on literature searches; synthesis is organized by tuning method. &
        Adds field-wide mapping of productivity, citations, collaboration, and themes; the survey provides a focused technical view of one topic. \\
        
        \cite{ADRcreviewPL} &
        ADRC solutions applied to electric drives. &
        No explicit coverage period stated. &
        Application-focused technical review; no field-wide bibliometric analysis reported. &
        Places electric-drive research in a broader longitudinal and thematic context and compares it with other ADRC applications. \\
        
        
        \textit{Present study} &
        ADRC research as a whole: publication and citation development, authors, countries and institutions, sources, document types, subject areas, international collaboration, co-authorship, and author-keyword frequencies and trends. &
        Explicit coverage period stated: 2001--2025. &
        7,737 English-language journal articles and conference papers indexed in Scopus; bibliometric performance analysis and science mapping, with temporal comparisons. &
        Provides a quantitative, field-wide account of the structure and development of ADRC research. It complements technical reviews but does not replace detailed evaluation of individual control methods. \\

        \hline
    \end{tabularx}
\endgroup
\end{landscape}
\clearpage

The present study complements these technical reviews by examining ADRC research across a broad body of publications. Bibliometric analysis provides a suitable framework for this purpose. It uses publication and citation metadata to characterize research activity and map relationships among publications, authors, institutions, countries, and topics~\cite{Ellegard,Donthu}. Performance analysis describes output and scholar visibility, while science mapping examines the intellectual, social, and thematic relationships represented in the literature. These approaches differ from systematic literature reviews and meta-analysis, which synthesize study findings to answer focused questions or combine comparable results. Table~\ref{tab:CompareMethods} summarizes the differences.

Accordingly, this study presents an integrated bibliometric and scientometric analysis of 7,737 English-language journal articles and conference papers indexed in Scopus and published during 2001--2025. It combines performance analysis of publication and citation patterns, authors, countries and institutions, publication sources, document types, and Scopus subject areas with science mapping of collaboration, co-authorship, and author-keyword frequencies and trends. Frequently cited documents and references are examined to characterize the literature's citation foundations. Temporal comparisons trace changes in publication activity and disciplinary profile. 

Consistent with principles for the responsible use of research metrics, the indicators are used here to describe patterns in the ADRC literature, not to set publication targets or evaluate individual researchers~\cite{Hicks2015}. Publication and citation counts alone cannot establish the rigor, substance, or value of individual contributions. The analysis therefore makes claims about field-level development and citation visibility, rather than about the quality of individual researchers or their work.

The study addresses four research questions (RQ), covering temporal development, prominent contributors and cited works, collaboration, and thematic and disciplinary change:
\begin{itemize}
    \item \textbf{RQ1}: How have ADRC publication output and citation patterns developed during 2001--2025?
    \item \textbf{RQ2}: Which authors, institutions, countries, and publication sources are most prominent in the retrieved literature, and which documents and references are most cited?
    \item \textbf{RQ3}: How is collaboration organized within ADRC research, both among authors and across countries?
    \item \textbf{RQ4}: Which technical and application themes are represented in the author-keyword frequencies and trends, and how has the disciplinary profile of ADRC research changed over time?
\end{itemize}

Together, this analysis provides a field-level account of ADRC research that complements technical reviews. They connect publication and citation patterns with the contributors, collaborations, themes, and disciplinary areas represented in the Scopus corpus.

\begin{table}[t]
    \centering
    \small
    \setlength{\tabcolsep}{3pt}
    \renewcommand{\arraystretch}{1.15}
    \caption{A simplified comparison of bibliometric analysis, meta-analysis, and systematic literature review.}
    \label{tab:CompareMethods}
    \rowcolors{2}{white}{gray!10}
    \begin{tabularx}{\linewidth}{@{}p{2.15cm}
        >{\raggedright\arraybackslash}X
        >{\raggedright\arraybackslash}X
        >{\raggedright\arraybackslash}X@{}}
        \hline
        \textbf{Feature} &
        \textbf{Bibliometric analysis} &
        \textbf{Meta-analysis} &
        \textbf{Systematic literature review} \\
        \hline
        Objective &
        Map research activity and relationships &
        Estimate pooled effects or associations &
        Answer a focused research question \\

        Unit of analysis &
        Publication and citation metadata &
        Comparable study results or effect sizes &
        Eligible studies and their findings \\

        Synthesis &
        Performance indicators and network analysis &
        Statistical synthesis and heterogeneity analysis &
        Protocol-based search, selection, appraisal, and synthesis \\

        Typical output &
        Publication, citation, collaboration, and thematic patterns &
        Pooled estimates and, where appropriate, moderator analysis &
        Structured qualitative and/or quantitative evidence synthesis \\

        Main limitation &
        Does not by itself assess technical validity or causal effectiveness &
        Requires sufficiently comparable quantitative results &
        Conclusions depend on the review question and procedures \\
        \hline
    \end{tabularx}
\end{table}

By connecting these perspectives, the study offers researchers and graduate students a structured entry point to the ADRC literature and helps established researchers assess research concentrations, dissemination channels, and potential collaboration opportunities. For practitioners, it identifies actively studied application domains and relevant literature for subsequent technical evaluation. A nomenclature list on p.~\pageref{tab:nomenclature} defines the symbols and acronyms used in the paper and can be consulted as needed. The following sections describe the dataset and analytical procedures, present the performance and science-mapping results, and discuss their implications and limitations.

\section{Methods}
\label{sec:methods}

\subsection{Analytical techniques and metrics}
\label{sec:usedTechniques}

The study combines performance analysis and science mapping to characterize the development, distribution, and structure of ADRC research. Performance analysis uses total publications (TP) to describe research output and total citations (TC), as recorded in Scopus at the time of data extraction (27 April 2026), to describe accumulated citation visibility. Annual publication counts and temporal comparisons describe changes in research activity, while citations per paper (CPP), calculated as \(\mathrm{CPP}=\mathrm{TC}/\mathrm{TP}\), summarize average citation visibility.
Author productivity is examined by grouping authors according to their publication counts and comparing the size of each group. Publication and citation counts describe output and accumulated attention; they do not establish the methodological quality or practical effectiveness of the research. Citation comparisons should also be considered in light of publication age and the time available for citations to accumulate. Table~\ref{tab:PerfAnal} summarizes the performance indicators used in Section~\ref{sec:macro}.



\begin{table}[h]
    \centering
    \small
    \caption{Indicators and analyses used in the performance analysis section.}
    \label{tab:PerfAnal}
    \rowcolors{2}{white}{gray!10}
    \begin{tabularx}{\linewidth}{@{}p{0.08\linewidth}p{0.32\linewidth}X@{}}
        \hline
        \textbf{Section} & \textbf{Indicator or analysis} & \textbf{Purpose} \\
        \hline
        \ref{sec:TPandCit}
        & Main bibliometric indicators (TP, CAGR, TC, CPP, and others; full list in Table~\ref{tab:bibliometric_indicators})
        & Characterize the volume and temporal development of ADRC research, together with its accumulated and average citation visibility. \\

        \ref{sec:authorProdDist}
        & Author productivity distribution
        & Describe the number and proportion of authors at different publication-output levels and the concentration of productivity. \\
        \hline
    \end{tabularx}
\end{table}


Science mapping complements these indicators by describing the publication landscape and examining relationships within it. Descriptive analyses summarize contributors and publication patterns, while relational analyses examine connections among countries, authors, cited authors, and keywords. International collaboration analysis links countries represented in jointly authored publications, while the author-level co-authorship network links researchers through shared publications. The co-citation analysis links cited authors that appear together in reference lists, showing which authors share citation connections in this corpus. Author-keyword frequency and trend analysis counts the terms supplied by authors and compares their prevalence across selected periods to identify frequently used keywords and changes in their relative prominence.

In these networks, nodes represent the entities being analyzed, and links represent the bibliographic relationships between them. Link weights indicate the frequency of a relationship, for example, the number of shared publications, or times two authors were cited together. Network patterns and clusters are interpreted in the context of the underlying publications and terminology: co-citation shows associations, whose substantive meaning requires further interpretation. 
Table~\ref{tab:SciMap} summarizes the descriptive and relational analyses used in the science-mapping section, Section~\ref{sec:temporal}.

\begin{table}[htbp]
    \centering
    \small
    \caption{Descriptive analyses and mapping techniques used in the science mapping section.}
    \label{tab:SciMap}
    \rowcolors{2}{white}{gray!10}
    \begin{tabularx}{\linewidth}{@{}p{0.08\linewidth}p{0.32\linewidth}X@{}}
        \hline
        \textbf{Section} & \textbf{Indicator or analysis} & \textbf{Purpose} \\
        \hline
        \ref{sec:MostContrCountr}
        & Country and institution profiles
        & Identify leading contributors and characterize the geographical and institutional distribution of research output. \\

        \ref{sec:MostContrAuth}
        & Author profiles
        & Identify the most productive researchers and characterize their contributions. \\

        \ref{sec:MostContrPaper}
        & Citation analysis and paper rankings
        & Identify publications receiving substantial scholarly attention. \\

        \ref{sec:PublPerSource}
        & Publication distribution by source
        & Identify major publication outlets and characterize distribution patterns. \\

        \ref{sec:PublPerType}
        & Publication distribution by document type
        & Characterize the composition and temporal evolution of journal articles and conference papers. \\

        \ref{sec:PublPerSubj}
        & Publication distribution by subject area
        & Characterize the disciplinary profile and its temporal development using Scopus subject classifications. \\

        \ref{sec:InternCooper}
        & International cooperation analysis
        & Examine publication-based partnerships between countries and the geographical organization of collaboration. \\

        \ref{sec:CoauthNetw}
        & Co-authorship network
        & Examine collaborative relationships, author groups, and connections among researchers. \\

        \ref{sec:CoCitNetwAuthors}
        & Co-citation network of authors
        & Identify authors whose works are frequently cited together, revealing shared intellectual foundations. \\

        \ref{sec:CoCitNetwSources}
        & Co-citation network of sources
        & Identify publication sources that are frequently cited together, revealing shared intellectual foundations across the literature. \\

        \ref{sec:KeywordCooccur}
        & Keyword frequencies and temporal trends
        & Characterize the relative prominence and temporal evolution of keywords representing ADRC concepts, methods, and application areas. \\
        \hline
    \end{tabularx}
\end{table}

\subsection{Data collection and corpus preprocessing}
\label{sec:dataCollection}

The Scopus\footnote{\url{https://www.scopus.com}} database was selected as the sole data source for this bibliometric and scientometric study because of its multidisciplinary coverage, its indexing of journal articles and conference papers, and its structured bibliographic and citation metadata.
These features are relevant to ADRC research, which spans engineering and computational disciplines and is distributed through journals and conference proceedings.
Scopus export formats are also compatible with commonly used bibliometric tools.
Using one database provides a consistent source and metadata framework and reduces the need for cross-database record matching and citation reconciliation.
The results should nevertheless be interpreted within Scopus coverage and the retrieval criteria used here, rather than as an exhaustive representation of all ADRC research.

The Scopus search query below defines the study's retrieval scope:
\begin{lstlisting}
    ( TITLE-ABS-KEY ( adrc ) OR TITLE-ABS-KEY ( active disturbance rejection control ) ) AND PUBYEAR > 2000 AND PUBYEAR < 2026 AND ( LIMIT-TO ( PUBSTAGE , "final" ) ) AND ( LIMIT-TO ( DOCTYPE , "ar" ) OR LIMIT-TO ( DOCTYPE , "cp" ) ) AND ( LIMIT-TO ( SUBJAREA , "ENGI" ) OR LIMIT-TO ( SUBJAREA , "COMP" ) OR LIMIT-TO ( SUBJAREA , "MATH" ) OR LIMIT-TO ( SUBJAREA , "ENER" ) OR LIMIT-TO ( SUBJAREA , "PHYS" ) OR LIMIT-TO ( SUBJAREA , "MATE" ) OR LIMIT-TO ( SUBJAREA , "DECI" ) OR LIMIT-TO ( SUBJAREA , "CENG" ) OR LIMIT-TO ( SUBJAREA , "CHEM" ) ) AND ( LIMIT-TO ( LANGUAGE , "English" ) )
\end{lstlisting}
The query combines the acronym \textit{ADRC} with the unquoted terms \textit{active}, \textit{disturbance}, \textit{rejection}, and \textit{control} using the Boolean operator OR. The search covers titles, abstracts, and keywords, so it retrieves records containing the acronym or all four terms in these fields. This part of the search strategy was designed as a compromise between retrieval breadth and topical precision. The acronym \textit{ADRC} was included to capture publications that use the abbreviation without spelling out the full term. The four unquoted terms were included to retrieve publications that use the full terminology, even when the words do not occur together as a phrase, as in \textit{active disturbance rejection-based control}. This broader formulation was intended to reduce the risk of missing relevant records because of differences in wording or indexing, while accepting that some retrieved records might not focus directly on ADRC.
The publication window, 2001--2025, defines a 25-year period and excludes the incomplete year 2026.
The document-type filters retain journal articles and conference papers, while excluding reviews, books, editorials, and other document types.
The final-publication-stage filter excludes articles in press and favors records with established publication details.
The selected Scopus subject areas cover engineering, computer science, mathematics, energy, physics and astronomy, materials science, decision sciences, chemical engineering, and chemistry.
The English-language filter defines the study's focus on English-language dissemination and provides a common language for text-based analyses.
These limits bound the corpus; the results should therefore be understood in relation to the selected language, document types, subject areas, and publication years.

The Scopus search returned a total of 7,743 documents with 45 metadata fields, which were exported in CSV format and served as the dataset for subsequent bibliometric analysis. Before that, the raw data was pre-processed to ensure the consistency and reliability of bibliometric indicators. This step included, for example, the standardization of author names, the merging of records associated with multiple Scopus electronic identifiers (e.g., Chen, Z. \#57196284565 vs. Chen, Z. \#55558571000), and the normalization of diacritics to their English equivalents (e.g., Sira-Ramirez, H. vs. Sira-Ramírez, H.), and removing six duplicate records. The resulting deduplicated corpus comprises 7,737 publications and forms the basis for all analyses reported in this paper. The Scopus export is provided as supplementary material to support transparency and reproducibility.

Table~\ref{tab:metadata_completeness} indicates high completeness of the bibliographic metadata required for the principal analysis in this study. Authors, author Scopus electronic identifiers, titles, publication years, Scopus citation counts, and document types are available for all records, enabling publication trends, author productivity, co-authorship patterns, citation indicators, and document-type distributions to be examined without excluding publications because these fields are missing. Source titles, references, and affiliations are also nearly complete, with only 5, 8, and 11 missing records, respectively, suggesting limited aggregate data loss in source-level analyses, reference-based mapping, and geographical and institutional comparisons. Nevertheless, even small omissions may affect individual entities or network links. DOI coverage of 95.7\% supports record matching and duplicate detection, but the 333 publications without DOIs require alternative matching criteria rather than automatic exclusion. Publisher coverage of 90.6\% introduces some uncertainty into publisher-level comparisons, although this field is not essential to the principal analysis considered here. More consequential limitations concern index keywords and author keywords, which are missing from 9.8\% and 12.5\% of records, respectively. Keyword frequency and trend analysis therefore represents the publications with available keyword metadata and may underrepresent particular topics or periods if missingness is unevenly distributed. Using both keyword types may broaden thematic coverage, but the table alone does not establish their combined completeness because the overlap between missing fields is unknown. Funding details exhibit the lowest completeness (50.8\%), limiting comprehensive comparisons of funding sources and preventing absent metadata from being interpreted as evidence that a publication received no funding. 

Overall, the dataset provides a strong basis for the planned performance and collaboration analyses, while thematic and funding-related findings require greater interpretive caution. Completeness measures describe field availability, not metadata accuracy; author disambiguation, affiliation harmonization, and keyword and reference normalization remain important for reliable analysis.

\begin{table}[h]
    \centering
    \caption{Completeness of bibliographic metadata fields.}
    \label{tab:metadata_completeness}
    \resizebox{.5\textwidth}{!}{%
    \rowcolors{2}{white}{gray!10}
    \begin{tabular}{lll}
    \hline
    \textbf{Field} & \textbf{Completeness (\%)} & \textbf{Missing records} \\
    \hline
    Authors                              & 100.0 & 0    \\
    Author(s) ID                            & 100.0 & 0    \\
    Title                                      & 100.0 & 0    \\
    Year                                     & 100.0 & 0    \\
    Cited by                       (Scopus)  & 100.0 & 0    \\
    Document Type                                & 100.0 & 0    \\
    Source title                          & 99.9  & 5    \\
    References                                & 99.9  & 8    \\
    Affiliations                           & 99.9  & 11   \\
    DOI                             & 95.7  & 333  \\
    Publisher                                        & 90.6  & 728  \\
    Index Keywords                     & 90.2  & 758  \\
    Author Keywords                            & 87.5  & 969  \\
    Funding Details                                    & 50.8  & 3808 \\
    \hline
    \end{tabular}
    }
\end{table}

Data processing, statistical analysis, and descriptive visualizations were conducted primarily using the custom Python scripts.
Bibliometric network construction and cluster visualization were performed using VOSviewer, version 1.6.21~\cite{vanEck2010}.

\section{Results: Performance Analysis}
\label{sec:macro}

\subsection{Main bibliometric indicators}
\label{sec:TPandCit}

Table~\ref{tab:bibliometric_indicators} summarizes the main characteristics of the analyzed corpus, providing a quantitative baseline for the subsequent analyses. The corpus combines substantial publication growth with an uneven distribution of citation attention. Its 7,737 documents accumulated 113,016 citations, while the endpoint-based annual publication growth rate of 19.5\% indicates a pronounced expansion in research activity over the observation period. Citation accumulation, however, varies considerably across publications: the mean of 14.6 citations per document substantially exceeds the median of 3, indicating that highly cited contributions raise the average above the citation count of a typical document. Moreover, 1,706 publications (22.05\%) had received no citations at the time of data extraction. These aggregate differences motivate a closer examination of annual publication output and citation distributions, particularly because publications from different years have had unequal opportunities to accumulate citations. The analysis therefore begins with temporal trends before examining how research activity and citation impact are distributed across countries, subject areas, publication venues, and authors.

\begin{table}[h]
    \centering
    \caption{Main bibliometric indicators of the analyzed corpus.}
    \label{tab:bibliometric_indicators}
    \resizebox{.45\textwidth}{!}{%
    \rowcolors{2}{white}{gray!10}
    \begin{tabular}{lr}
    \hline
    \textbf{Indicator} & \textbf{Value} \\
    \hline
    Timespan                              & 2001--2025 \\
    Documents                             & 7,737      \\
    Sources                               & 1,982      \\
    Authors (Scopus IDs)                  & 18,226     \\
    Compound annual growth rate (CAGR, \%)         & 19.5       \\
    Mean document age (years)             & 5.1        \\
    Total citations (TC)                  & 113,016     \\
    Mean citations per document           & 14.6       \\
    Median citations per document         & 3.0        \\
    Cited documents (NCP)                 & 6,031      \\
    Proportion cited (PCP, \%)            & 78.0       \\
    Citations per cited publication (CCP) & 18.7       \\
    Corpus $h$-index                      & 123        \\
    Corpus $g$-index                      & 208        \\
    Corpus $i10$-index                    & 2,257       \\
    Corpus $i100$-index                   & 187        \\
    Mean references per document          & 23.4       \\
    Authors per document                  & 3.9       \\
    Sole-authored documents (\%)          & 2.4        \\
    Collaboration index (CI)              & 4.0       \\
    Collaboration coefficient (CC)        & 0.7      \\
    International co-authorship (\%)      & 14.6       \\
    \hline
    \end{tabular}
    }
\end{table}

\begin{figure}[pos=htbp]
    \centering
    \includegraphics[width=0.85\columnwidth]{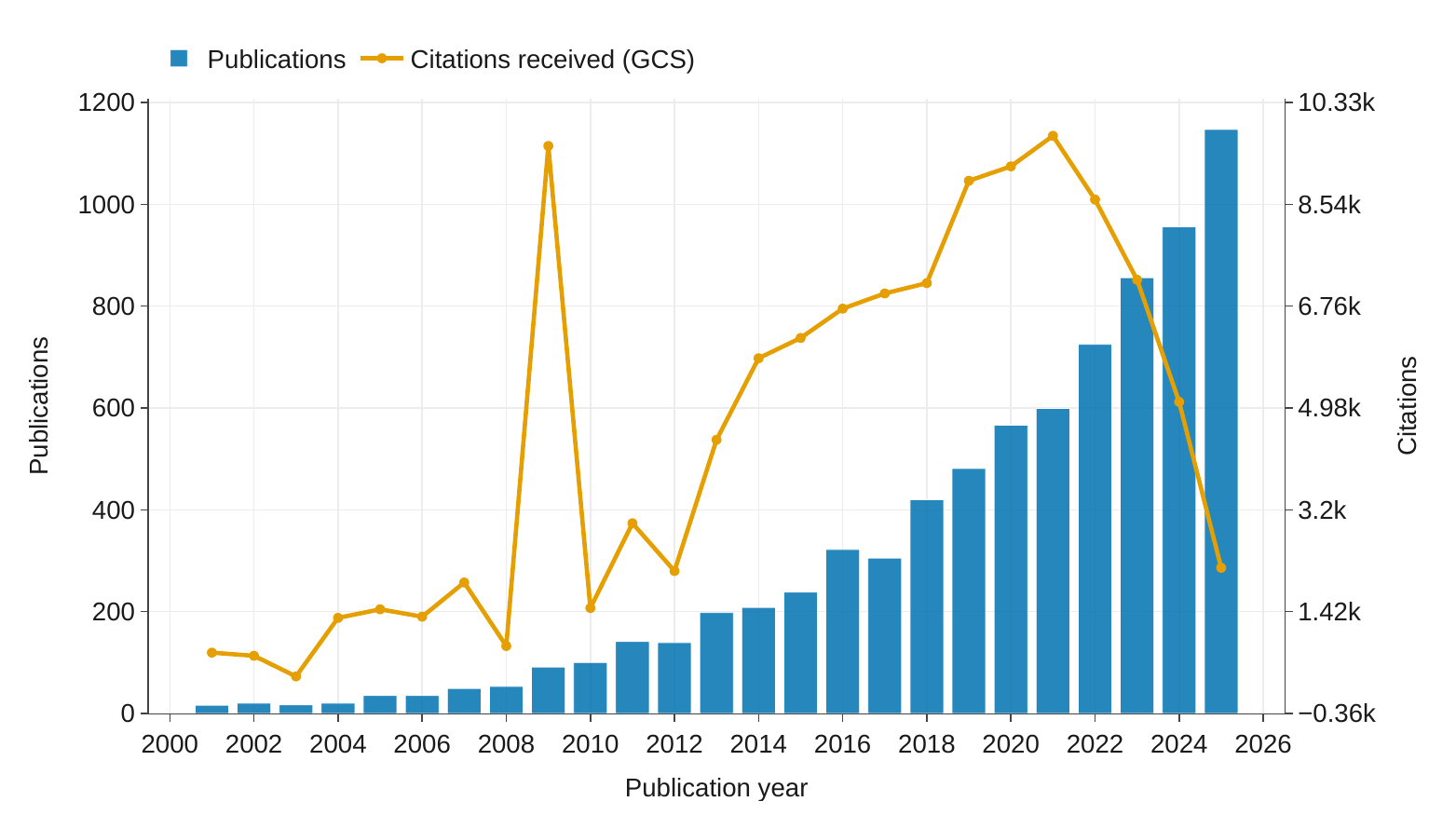}
    \caption{Publications and citations per year.}
    \label{fig:publicationsCitationsPerYear}
\end{figure}

Figure~\ref{fig:publicationsCitationsPerYear} shows that the annual publication output was expected to grow throughout the whole timespan of the analysis. The mean growth is characterized by the compund annual growth rate (CAGR) indicator, equal to 19.5\%, mentioned already in Table \ref{tab:bibliometric_indicators}.
Moreover, 4,283 publications, equivalent to 55.36\% of the corpus, appeared during 2021--2025, indicating that the literature captured by the search is predominantly recent and supporting the value of an updated research map. This expanding publication base was accompanied by a markedly uneven distribution of accumulated citations. The corpus-wide mean was 14.61 citations per publication, whereas the median was only three, showing that the average was strongly influenced by highly cited records and did not represent the citation visibility of a typical publication. The 78 most cited publications, approximately the top 1\% of the corpus, accounted for 24.83\% of all citations, while the 774 most cited publications, approximately the top 10\%, accounted for 65\%. These findings demonstrate substantial citation concentration and underline the importance of reporting distributional measures alongside aggregate citation totals. The prominence of individual contributions was especially evident in the 2009 publication cohort, which accumulated 9,567 citations across 91 records. Professor Han's 2009 paper~\cite{hanTIE} alone received 6,865 citations, accounting for 71.76\% of that cohort's citations and 6.07\% of citations to the entire corpus. The 2009 cohort had a median of 7 citations, and excluding Han's publication reduced its mean from 105.13 to 30.02 citations, confirming that the pronounced citation peak primarily reflected an exceptional individual contribution. By comparison, the 2021 cohort accumulated the highest citation total, 9,744 citations across 599 publications, with its most cited paper contributing only 2.47\%. Thus, similar aggregate citation totals arose through substantially different combinations of cohort size and citation concentration. This comparison does not, by itself, establish greater thematic diversity or stronger intellectual influence. Citations grouped by publication year represent accumulated citations received by each publication cohort, rather than citations received by ADRC research during the corresponding calendar year. Consequently, the lower totals and per-publication averages observed for recent cohorts should be interpreted in light of their shorter citation exposure. For example, the 2025 cohort had a mean of 1.91 citations, a median of zero, and an uncited share of 54.84\%, but these observations cannot establish declining relevance or research quality. Similarly, the corpus-wide uncited share of 22.05\% should be interpreted alongside the substantial proportion of recently published records. More comparable assessments of citation influence across publication years would require equal citation windows, while comparisons across research areas would additionally benefit from field normalization. Equal citation windows require citation-history data, and field normalization requires suitable reference populations; neither can be calculated from the exported aggregate ``Cited by'' counts alone. 

Taken together, the results reveal sustained expansion in publication output, substantial concentration of accumulated citation visibility, and a large recent literature whose longer-term citation influence remains incompletely observed. 

%

\subsection{Author productivity distribution}
\label{sec:authorProdDist}

Lotka's law describes how the number of authors changes as the number of their publications increases. In this study, authors were identified by Scopus Author ID, and each coauthor received one publication credit per paper. The resulting corpus contained 18,226 distinct authors and 30,467 author--publication links (Table~\ref{tab:author_productivity_distribution}). Most authors contributed only a few papers: 75.20\% contributed one, and 89.06\% contributed no more than two. The mean was 1.67 publications per author, while the median was one. Only 54 authors (0.30\%) contributed more than 20 papers; the maximum was 140.


\begin{table}[h]
    \centering
    \caption{Author productivity distribution.}
    \label{tab:author_productivity_distribution}
    \resizebox{.325\textwidth}{!}{%
    \rowcolors{2}{white}{gray!10}
    \begin{tabular}{lrr}
    \hline
    \textbf{Publications} & \textbf{Authors} & \textbf{Share (\%)} \\
    \hline
    1       & 13,706 & 75.20 \\
    2       & 2,526  & 13.86 \\
    3       & 823    & 4.52  \\
    4       & 413    & 2.27  \\
    5       & 222    & 1.22  \\
    6--10   & 376    & 2.06  \\
    11--20  & 106    & 0.58  \\
    21+     & 54     & 0.30  \\
    \hline
    \textbf{Total} & \textbf{18,226} & \textbf{100.00} \\
    \hline
    \end{tabular}
    }
\end{table}

The observed share of authors with one publication (75.20\%) was higher than the 60.79\% predicted by the classical Lotka model, which assumes that author numbers decline according to an inverse-square pattern. A more flexible version of the model was fitted to authors with 1--10 publications, excluding the small group with higher publication counts. Its exponent, denoted by $\alpha$, was 2.66 (standard deviation 0.07); this exponent describes how quickly the number of authors declines as publication counts rise. The classical model uses $\alpha=2$, so the higher fitted value indicates a steeper decline. The regression used to estimate $\alpha$ closely followed the data ($R^2=0.994$). The fitted model predicts that 77.69\% of authors have one publication, close to the observed 75.20\%.

The fitted model followed the observed distribution more closely than the classical model: the largest gap between the observed and predicted cumulative shares was 0.0249, compared with 0.14408 for the classical model. However, goodness-of-fit tests based on 5,000 simulated samples for each model indicated that neither model described the full distribution well. The test results, expressed as $p$-values, were $p<0.001$ for the classical model and $p\approx0.003$ for the fitted model; values below 0.05 are commonly taken as evidence of poor fit. For the fitted model, $\alpha$ was re-estimated for each simulated sample. These tests assume that authors' publication counts are independent, although coauthorship may affect that assumption. Thus, the fitted model is a closer approximation, but it does not fully capture the observed distribution.


\begin{figure}[pos=htbp]
    \centering
    \includegraphics[width=.7\columnwidth]{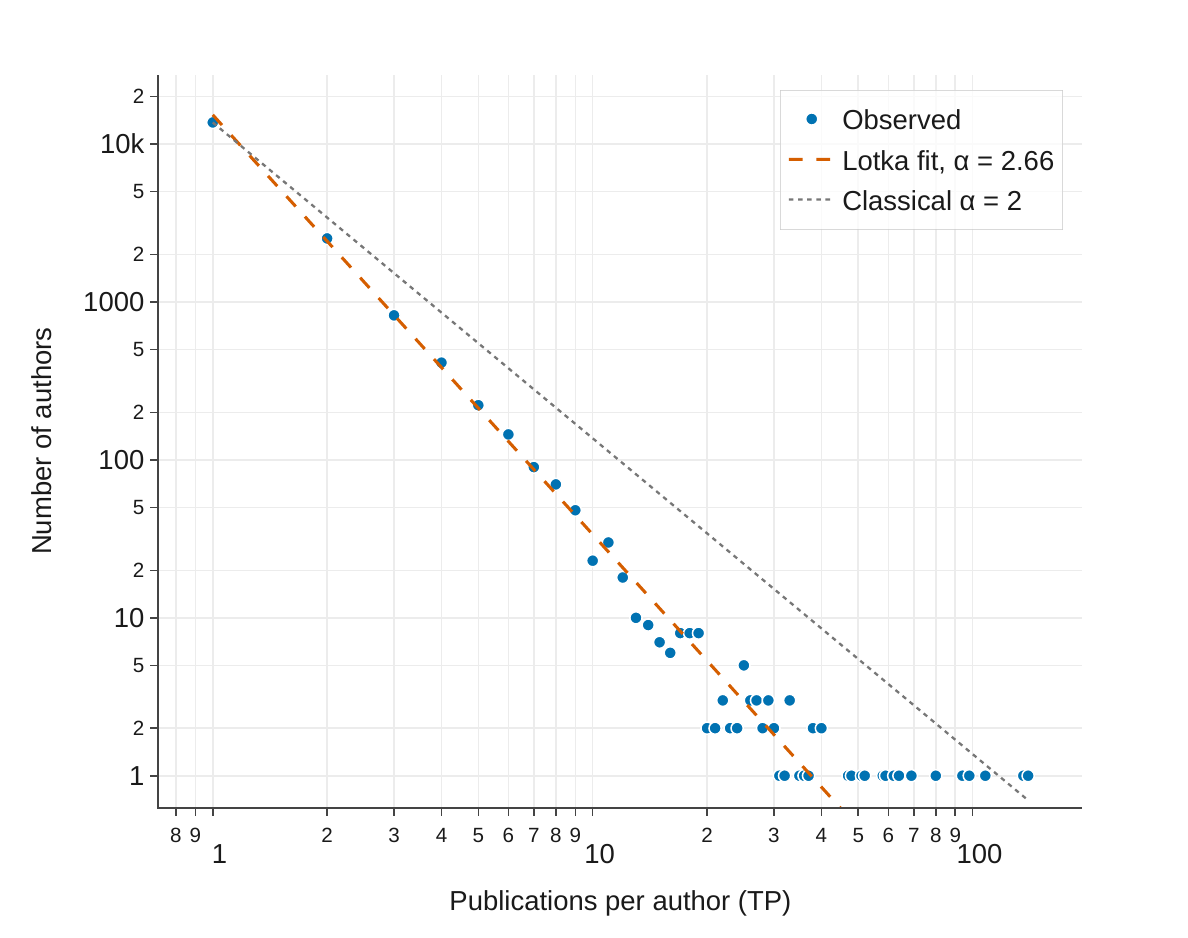}
    \caption{Author productivity distribution (Lotka's Law).}
    \label{fig:authorProductivityDistribution}
\end{figure}

\section{Results: Science Mapping}
\label{sec:temporal}

\subsection{Country and institution profiles}
\label{sec:MostContrCountr}

\begin{figure}[pos=htbp]
    \centering
    \includegraphics[width=.8\columnwidth]{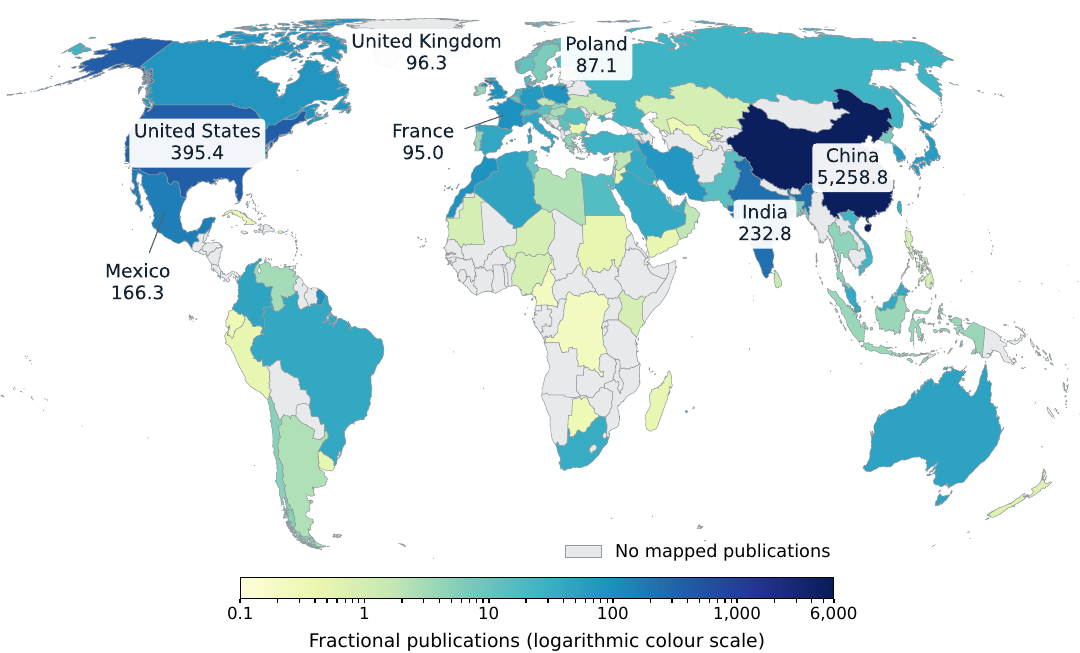}
    \caption{Geographic distribution of research activity.}
    \label{fig:geographic_activity}
\end{figure}

Figure~\ref{fig:geographic_activity} presents geographic research activity where country shading represents fractional publication counts, allocating \(1/n\) of each publication to each of its \(n\) distinct affiliation countries. Table~\ref{tab:top_countries} further highlights the strong geographical concentration of ADRC research and the distinction between publication productivity and citation impact. China dominates with 5,625 publications and 76,269 citations, exceeding the output of the USA, the second most productive country, by approximately 10.5 times. Its leading position persists under fractional counting ($TP_{\mathrm{frac}}=5,258.85$), while its $h$-index of 107 indicates substantial cumulative influence. However, Canada and the USA achieve the highest citations per publication among the listed countries (33.9 and 32.4, respectively), compared with 13.6 for China. Mexico ranks fourth in publication output, contributing 200 documents and 3,362 citations; despite publishing fewer documents than India, it achieves a higher CPP (16.8 versus 11.2). Poland ranks ninth, with 100 publications, 1,692 citations, and a comparable CPP of 16.9, while 90.0\% of its publications have received at least one citation. International collaboration also varies considerably: multi-country publications account for 75.0\% of output in both the UK and France and 49.3\% in the USA, compared with 30.5\% in Mexico, 22.0\% in Poland, and 12.2\% in China. These patterns distinguish China's predominance in volume and cumulative influence from the higher average citation impact and greater international participation of several smaller contributors. 
Comparisons should nevertheless account for overlapping country contributions under full counting and the absence of publication-year normalization in the citation indicators.

\begin{table}[htbp]
    \centering
    \caption{Bibliometric performance of the 15 most productive countries.}
    \label{tab:top_countries}
    \resizebox{\textwidth}{!}{%
    \rowcolors{2}{white}{gray!10}
    \begin{tabular}{lrrrrrrrrrrrrrrrrrr}
    \hline
    \textbf{Country} &
    \textbf{TP} &
    \textbf{TP$_{\mathrm{frac}}$} &
    \textbf{TC} &
    \textbf{CPP} &
    \textbf{NCP} &
    \textbf{PCP} &
    \textbf{CCP} &
    \textbf{$h$} &
    \textbf{$g$} &
    \textbf{$i10$} &
    \textbf{$i100$} &
    \textbf{First} &
    \textbf{Last} &
    \textbf{NAY} &
    \textbf{PAY} &
    \textbf{MCP} &
    \textbf{SCP} &
    \textbf{MCP (\%)} \\
    \hline
    China          & 5,625 & 5,258.85 & 76,269 & 13.6 & 4,261 & 75.8 & 17.9 & 107 & 182 & 1,514 & 121 & 2002 & 2025 & 24 & 234.38 & 689 & 4,936 & 12.2 \\
    USA  & 536   & 395.43   & 17,373 & 32.4 & 483   & 90.1 & 36.0 & 68  & 116 & 269   & 47  & 2001 & 2025 & 25 & 21.44  & 264 & 272   & 49.3 \\
    India          & 254   & 232.82   & 2,849  & 11.2 & 186   & 73.2 & 15.3 & 29  & 45  & 75    & 2   & 2002 & 2025 & 19 & 13.37  & 36  & 218   & 14.2 \\
    Mexico         & 200   & 166.33   & 3,362  & 16.8 & 173   & 86.5 & 19.4 & 25  & 52  & 75    & 8   & 2003 & 2025 & 16 & 12.50  & 61  & 139   & 30.5 \\
    UK & 164   & 96.32    & 3,918  & 23.9 & 141   & 86.0 & 27.8 & 34  & 58  & 79    & 8   & 2004 & 2025 & 20 & 8.20   & 123 & 41    & 75.0 \\
    France         & 164   & 94.98    & 3,214  & 19.6 & 140   & 85.4 & 23.0 & 27  & 51  & 76    & 5   & 2002 & 2025 & 24 & 6.83   & 123 & 41    & 75.0 \\
    Canada         & 110   & 79.58    & 3,729  & 33.9 & 97    & 88.2 & 38.4 & 27  & 60  & 48    & 11  & 2001 & 2025 & 23 & 4.78   & 58  & 52    & 52.7 \\
    Morocco        & 104   & 92.62    & 956    & 9.2  & 90    & 86.5 & 10.6 & 17  & 25  & 30    & 0   & 2014 & 2025 & 12 & 8.67   & 19  & 85    & 18.3 \\
    Poland         & 100   & 87.12    & 1,692  & 16.9 & 90    & 90.0 & 18.8 & 19  & 39  & 32    & 4   & 2009 & 2025 & 17 & 5.88   & 22  & 78    & 22.0 \\
    Japan          & 92    & 65.83    & 1,225  & 13.3 & 79    & 85.9 & 15.5 & 22  & 32  & 35    & 1   & 2001 & 2025 & 20 & 4.60   & 49  & 43    & 53.3 \\
    KSA   & 91    & 41.02    & 2,276  & 25.0 & 84    & 92.3 & 27.1 & 24  & 46  & 41    & 4   & 2006 & 2025 & 14 & 6.50   & 79  & 12    & 86.8 \\
    Australia      & 91    & 52.33    & 2,127  & 23.4 & 85    & 93.4 & 25.0 & 26  & 44  & 47    & 4   & 2009 & 2025 & 15 & 6.07   & 71  & 20    & 78.0 \\
    Germany        & 89    & 71.08    & 1,408  & 15.8 & 75    & 84.3 & 18.8 & 18  & 35  & 32    & 3   & 2001 & 2025 & 22 & 4.05   & 33  & 56    & 37.1 \\
    Iran           & 88    & 76.17    & 1,669  & 19.0 & 84    & 95.5 & 19.9 & 23  & 38  & 45    & 1   & 2006 & 2025 & 18 & 4.89   & 22  & 66    & 25.0 \\
    Algeria        & 85    & 49.62    & 746    & 8.8  & 74    & 87.1 & 10.1 & 14  & 23  & 24    & 0   & 2007 & 2025 & 17 & 5.00   & 59  & 26    & 69.4 \\
    \hline
    \end{tabular}%
    }
\end{table}

Table~\ref{tab:top_institutions} reveals a strong concentration of ADRC research output in Chinese institutions, which occupy fourteen of the fifteen listed positions. Beijing Institute of Technology leads in both full and fractional publication counts (297 and 208.58, respectively), followed by Beihang University and Tsinghua University. However, publication volume does not translate directly into citation impact. Despite ranking ninth by output, Cleveland State University records the highest citation total (9,665), citations per publication (61.2), and $h$-index (49), alongside 29 publications cited at least 100 times. The Academy of Mathematics and Systems Science similarly combines comparatively modest output (123 publications) with substantial citation impact (7,339 citations; 59.7 citations per publication) and the highest proportion of cited publications (95.1\%). Among the three most productive institutions, Tsinghua University achieves the highest citation average (24.9) and the largest number of publications with at least 100 citations (17). The University of Chinese Academy of Sciences\footnote{The University of Chinese Academy of Sciences and the Academy of Mathematics and Systems Science are distinct entities within the Chinese Academy of Sciences, linked through integrated research and education. Publications listing both affiliations contribute to both institutional totals under full counting.} stands out for its shorter publication history, beginning in 2015, and high annual productivity (13.55 publications per active year), although its fractional output falls to 57.93. Overall, the results distinguish institutions leading in publication volume from those achieving greater citation impact, while differences in publication age should be considered when interpreting accumulated citations.


\begin{table}[htbp]
    \centering
    \caption{Bibliometric performance of the 15 most productive institutions.}
    \label{tab:top_institutions}
    \resizebox{\textwidth}{!}{%
    \rowcolors{2}{white}{gray!10} 
    \begin{tabular}{lrrrrrrrrrrrrrrrr}
    \hline
    \textbf{Institution} &
    \textbf{Country} &
    \textbf{TP} &
    \textbf{TP$_{\mathrm{frac}}$} &
    \textbf{TC} &
    \textbf{CPP} &
    \textbf{NCP} &
    \textbf{PCP} &
    \textbf{CCP} &
    \textbf{$h$} &
    \textbf{$g$} &
    \textbf{$i10$} &
    \textbf{$i100$} &
    \textbf{First} &
    \textbf{Last} &
    \textbf{NAY} &
    \textbf{PAY} \\
    \hline
    Beijing Institute of Technology & China
    & 297 & 208.58 & 4,985 & 16.8 & 234 & 78.8 & 21.3 & 39 & 63 & 94 & 10 & 2006 & 2025 & 20 & 14.85 \\
    
    Beihang University & China
    & 217 & 150.98 & 4,048 & 18.7 & 180 & 82.9 & 22.5 & 31 & 58 & 75 & 10 & 2009 & 2025 & 17 & 12.76 \\
    
    Tsinghua University & China
    & 189 & 107.41 & 4,699 & 24.9 & 160 & 84.7 & 29.4 & 36 & 64 & 88 & 17 & 2002 & 2025 & 24 & 7.88 \\
    
    North China Electric Power University & China
    & 180 & 134.62 & 2,740 & 15.2 & 157 & 87.2 & 17.5 & 30 & 46 & 66 & 2 & 2004 & 2025 & 19 & 9.47 \\
    
    Harbin Institute of Technology & China
    & 170 & 125.78 & 3,508 & 20.6 & 136 & 80.0 & 25.8 & 27 & 55 & 69 & 9 & 2005 & 2025 & 17 & 10.00 \\
    
    Tianjin University & China
    & 168 & 114.58 & 2,627 & 15.6 & 143 & 85.1 & 18.4 & 25 & 47 & 55 & 5 & 2009 & 2025 & 17 & 9.88 \\
    
    Nankai University & China
    & 163 & 103.45 & 2,742 & 16.8 & 143 & 87.7 & 19.2 & 30 & 46 & 71 & 2 & 2009 & 2025 & 15 & 10.87 \\
    
    Nanjing University of Aeronautics and Astronautics & China
    & 160 & 114.78 & 1,660 & 10.4 & 125 & 78.1 & 13.3 & 22 & 35 & 40 & 3 & 2008 & 2025 & 15 & 10.67 \\
    
    Cleveland State University & USA
    & 158 & 103.18 & 9,665 & 61.2 & 149 & 94.3 & 64.9 & 49 & 96 & 106 & 29 & 2001 & 2025 & 24 & 6.58 \\
    
    University of Chinese Academy of Sciences & China
    & 149 & 57.93 & 2,875 & 19.3 & 123 & 82.6 & 23.4 & 27 & 49 & 66 & 7 & 2015 & 2025 & 11 & 13.55 \\
    
    Northwestern Polytechnical University & China
    & 133 & 91.23 & 2,136 & 16.1 & 101 & 75.9 & 21.1 & 25 & 43 & 42 & 4 & 2010 & 2025 & 15 & 8.87 \\
    
    Southeast University & China
    & 132 & 83.78 & 3,570 & 27.0 & 109 & 82.6 & 32.8 & 32 & 57 & 60 & 11 & 2013 & 2025 & 12 & 11.00 \\
    
    Academy of Mathematics and Systems Science & China
    & 123 & 55.25 & 7,339 & 59.7 & 117 & 95.1 & 62.7 & 40 & 85 & 79 & 22 & 2010 & 2025 & 16 & 7.69 \\
    
    Tianjin University of Technology & China
    & 117 & 90.70 & 1,339 & 11.4 & 82 & 70.1 & 16.3 & 18 & 34 & 31 & 3 & 2010 & 2025 & 16 & 7.31 \\
    
    Nanjing University of Science and Technology & China
    & 98 & 75.70 & 1,651 & 16.8 & 79 & 80.6 & 20.9 & 16 & 39 & 35 & 2 & 2012 & 2025 & 14 & 7.00 \\
    \hline
    \end{tabular}%
    }
\end{table}

\subsection{Author profiles}
\label{sec:MostContrAuth}


Table~\ref{tab:top_authors} reveals distinct patterns of productivity and citation impact among the leading ADRC researchers. Z.~Gao combines the highest publication output (140 papers) with the largest citation total (9,333), the highest $h$-index (48), and 29 publications receiving at least 100 citations, indicating both sustained participation and substantial influence within the analyzed corpus. His publications span 2001--2025, connecting the earliest years of the observation period with current research. However, productivity and citation impact do not yield identical rankings. B.-Z. Guo achieves the highest citations per publication (CPP, 68.2) with 58 papers, while W.~Xue (52.6) and Y.~Xia (45.5) also attain comparatively high citation averages despite lower publication counts. These differences indicate that substantial scholarly visibility is associated with several publication profiles, rather than simply with the largest output. Conversely, Z.~Chen, M.~Sun, and Q.~Sun rank among the most productive authors but exhibit more moderate CPP values (18.4--19.0); Chen also records the highest output per active publication year (9.07), distinguishing publication intensity from cumulative influence. Fractional counting further changes the relative positions: Guo rises from eleventh by full publication count to third by fractional output, while H.~Sira-Ramirez rises from sixth to fourth. Across the listed authors, fractional counts represent approximately 19.5--44.9\% of full counts, demonstrating the importance of accounting for shared authorship when comparing productivity, although fractional credit does not measure individual intellectual contributions. Citation coverage provides another complementary perspective: all 52 publications attributed to R.~Madonski have received citations, while D.~Li combines similarly broad coverage (96.8\%) with 12 publications cited at least 100 times. The presence of Sira-Ramirez and A. Luviano-Juarez among the leading contributors further illustrates the diversity of the field's prominent author profiles. Collectively, these results identify a sustained core of productive researchers alongside authors whose comparatively smaller outputs achieve substantial citation visibility. Nevertheless, the indicators describe performance within the retrieved ADRC corpus, rather than complete research careers, and citation comparisons remain sensitive to publication age, document type, and shared authorship; coauthored publications and their citations therefore cannot be summed across authors as independent contributions to the field.

\begin{table}[h]
    \centering
    \caption{Bibliometric performance of the 15 most productive authors.}
    \label{tab:top_authors}
    \resizebox{\textwidth}{!}{%
    \rowcolors{2}{white}{gray!10} 
    \begin{tabular}{rlrrrrrrrrrrrrrrr}
    \hline
    \textbf{Author} &
    \textbf{TP} &
    \textbf{TP$_{\mathrm{frac}}$} &
    \textbf{TC} &
    \textbf{CPP} &
    \textbf{NCP} &
    \textbf{PCP} &
    \textbf{CCP} &
    \textbf{$h$} &
    \textbf{$g$} &
    \textbf{$i10$} &
    \textbf{$i100$} &
    \textbf{First} &
    \textbf{Last} &
    \textbf{NAY} &
    \textbf{PAY} \\
    \hline
    Gao, Zhiqiang \orcidlink{0000-0003-4011-5630}
    & 140 & 46.22 & 9,333 & 66.7 & 133 & 95.0 & 70.2 & 48 & 95 & 96 & 29 & 2001 & 2025 & 24 & 5.83 \\
    
    Chen, Zengqiang \orcidlink{0000-0002-1415-4073}
    & 136 & 29.43 & 2,501 & 18.4 & 122 & 89.7 & 20.5 & 29 & 45 & 66 & 2 & 2009 & 2025 & 15 & 9.07 \\
    
    Sun, Mingwei \orcidlink{0000-0002-0974-6525}
    & 108 & 23.48 & 2,023 & 18.7 & 97 & 89.8 & 20.9 & 28 & 41 & 52 & 1 & 2009 & 2025 & 15 & 7.20 \\
    
    Sun, Qinglin \orcidlink{0000-0002-8118-2285}
    & 98 & 20.05 & 1,865 & 19.0 & 87 & 88.8 & 21.4 & 25 & 40 & 48 & 2 & 2011 & 2025 & 12 & 8.17 \\
    
    Li, Donghai \orcidlink{0000-0002-0833-8108}
    & 94 & 21.70 & 2,936 & 31.2 & 91 & 96.8 & 32.3 & 27 & 52 & 54 & 12 & 2003 & 2025 & 18 & 5.22 \\
    
    Sira-Ramirez, Hebertt \orcidlink{0000-0003-0118-4764}
    & 80 & 24.25 & 1,996 & 24.9 & 73 & 91.2 & 27.3 & 20 & 43 & 41 & 5 & 2011 & 2025 & 15 & 5.33 \\
    
    Zhou, Xuesong \orcidlink{0000-0003-3193-3498}
    & 69 & 17.28 & 584 & 8.5 & 53 & 76.8 & 11.0 & 15 & 21 & 22 & 0 & 2010 & 2025 & 12 & 5.75 \\
    
    Xia, Yuanqing \orcidlink{0000-0002-5977-4911}
    & 64 & 16.08 & 2,909 & 45.5 & 57 & 89.1 & 51.0 & 29 & 53 & 39 & 10 & 2007 & 2025 & 18 & 3.56 \\
    
    Xue, Wenchao \orcidlink{0000-0003-0637-9413}
    & 62 & 17.10 & 3,262 & 52.6 & 58 & 93.5 & 56.2 & 25 & 57 & 37 & 9 & 2011 & 2025 & 15 & 4.13 \\
    
    Ma, Youjie \orcidlink{0009-0009-7806-2061}
    & 59 & 14.52 & 494 & 8.4 & 46 & 78.0 & 10.7 & 13 & 20 & 18 & 0 & 2010 & 2024 & 11 & 5.36 \\
    
    Guo, Bao-Zhu \orcidlink{0000-0001-9078-0001}
    & 58 & 26.02 & 3,956 & 68.2 & 52 & 89.7 & 76.1 & 28 & 58 & 37 & 12 & 2011 & 2024 & 14 & 4.14 \\
    
    Madonski, Rafal \orcidlink{0000-0002-1798-0717}
    & 52 & 13.33 & 1,687 & 32.4 & 52 & 100.0 & 32.4 & 19 & 40 & 29 & 5 & 2011 & 2025 & 13 & 4.00 \\
    
    Tan, Wen \orcidlink{0000-0002-8239-4132}
    & 51 & 18.47 & 1,356 & 26.6 & 49 & 96.1 & 27.7 & 18 & 36 & 24 & 2 & 2008 & 2025 & 14 & 3.64 \\
    
    Wu, Zhenlong \orcidlink{0000-0001-5730-5997}
    & 48 & 9.35 & 976 & 20.3 & 45 & 93.8 & 21.7 & 17 & 30 & 26 & 3 & 2015 & 2025 & 11 & 4.36 \\
    
    Luviano-Juarez, Alberto \orcidlink{0000-0001-8790-4165}
    & 47 & 11.87 & 910 & 19.4 & 43 & 91.5 & 21.2 & 14 & 29 & 26 & 2 & 2011 & 2025 & 15 & 3.13 \\
    \hline
    \end{tabular}%
    }
\end{table}


\subsection{Citation analysis and paper rankings}
\label{sec:MostContrPaper}

Table~\ref{tab:top_cited_documents} shows a concentrated citation profile: the 15 documents represent 0.19\% of the corpus but account for 12.94\% of its global citations. Han's seminal paper~\cite{hanTIE} leads with 6,865 global citations, or 46.9\% of the citations received by these 15 documents, and also has the highest local citation count (2,771). Gao's paradigm-shift paper~\cite{paradigm} has the highest LCS/GCS ratio among the listed documents (61.2\%), indicating that a comparatively large share of its global citations comes from within the retrieved corpus. The converter and motor-control studies by Sun and Gao~\cite{sun2005dsp} and Su et al.~\cite{su2005automatic} also receive local citations (201 and 100, respectively), alongside substantial global citation counts. Their presence among the highly cited documents, together with convergence, stability, and methodological studies~\cite{guo2011convergence,zheng2007stability,huang2014,guo2013}, suggests that the literature's influential contributions include both theoretical analysis and application-oriented work. By contrast, the virtual-impedance and output-regulation papers~\cite{wang2014virtual,huang2004general} have many global citations but only 5 and 11 local citations, respectively, which is a good indicator of them not being in the ADRC domain (see note below Table \ref{tab:top_cited_documents}). Thus, their citation visibility extends more broadly beyond the retrieved corpus. The selected documents span publication years 2004--2017, so their cumulative citation counts reflect different lengths of time in which to accumulate citations.


\begin{table}[h]
    \centering
    \caption{The 15 most globally cited documents.}
    \label{tab:top_cited_documents}
    \resizebox{\textwidth}{!}{%
    \rowcolors{2}{white}{gray!10} 
    \begin{tabular}{llrrrrr}
    \hline
    \textbf{Authors} &
    \textbf{Title} &
    \textbf{Year} &
    \textbf{Ref.} &
    \textbf{GCS} &
    \textbf{LCS} &
    \textbf{CY} \\
    \hline
    Han J.
    & From PID to active disturbance rejection control
    & 2009
    & \cite{hanTIE}
    & 6,865 & 2,771 & 403.8 \\
    
    Gao Z.
    & Active disturbance rejection control: a paradigm shift in feedback control system design
    & 2006
    & \cite{paradigm}
    & 956 & 585 & 47.8 \\
    
    Guo B.-Z.; Zhao Z.-L.
    & On the convergence of an extended state observer for nonlinear systems with uncertainty
    & 2011
    & \cite{guo2011convergence}
    & 941 & 265  & 62.7  \\
    
    Huang Y.; Xue W.
    & Active disturbance rejection control: methodology and theoretical analysis
    & 2014
    & \cite{huang2014}
    & 899 & 490  & 74.9  \\
    
    Wang X.; et al.
    & Virtual-impedance-based control for voltage-source and current-source converters
    & 2015
    & \cite{wang2014virtual}
    & 661 & 5  & 60.1  \\
    
    Zheng Q.; et al.
    & On stability analysis of active disturbance rejection control for nonlinear time-varying plants with unknown dynamics
    & 2007
    & \cite{zheng2007stability}
    & 655 & 249  & 34.5  \\
    
    Huang J.; Chen Z.
    & A general framework for tackling the output regulation problem
    & 2004
    & \cite{huang2004general}
    & 532 & 11  & 24.2  \\
    
    Gao Z.
    & On the centrality of disturbance rejection in automatic control
    & 2014
    & \cite{gao2014centrality}
    & 469 & 196  & 39.1  \\
    
    Yao J.; Deng W.
    & Active disturbance rejection adaptive control of hydraulic servo systems
    & 2017
    & \cite{yao2017active}
    & 438 & 60  & 48.7  \\
    
    Xue W.; et al.
    & ADRC with adaptive extended state observer and its application to air-fuel ratio control in gasoline engines
    & 2015
    & \cite{xue2015}
    & 425 & 200  & 38.6  \\
    
    Sun B.; Gao Z.
    & A DSP-based active disturbance rejection control design for a 1-kW H-bridge dc--dc power converter
    & 2005
    & \cite{sun2005dsp}
    & 383 & 201  & 18.2  \\
    
    Sira-Ramirez H.; et al.
    & On the control of the permanent magnet synchronous motor: an active disturbance rejection control approach
    & 2014
    & \cite{sira2014}
    & 366 & 161  & 30.5  \\
    
    Zheng Q.; et al.
    & A practical approach to disturbance decoupling control
    & 2009
    & \cite{zheng2009}
    & 363 & 183  & 21.4  \\
    
    Su Y.X.; et al.
    & Automatic disturbances rejection controller for precise motion control of permanent-magnet synchronous motors
    & 2005
    & \cite{su2005automatic}
    & 361 & 100  & 17.2  \\
    
    Guo B.-Z.; Zhao Z.-L.
    & On convergence of the nonlinear active disturbance rejection control for MIMO systems
    & 2013
    & \cite{guo2013}
    & 309 & 156  & 23.8  \\
    \hline
    \end{tabular}%
    }
    \parbox{\textwidth}{\footnotesize
    \textit{Note:} Articles \cite{wang2014virtual} and \cite{huang2004general} are not on ADRC; their inclusion reflect the compromise in the search query between broad coverage and specificity.
    }
\end{table}

Table~\ref{tab:top_citations_per_year} complements the cumulative citation ranking by listing documents with high lifetime average annual citation counts. Nine of the 15 papers (60\%) were published during 2021--2024. Han's paper~\cite{hanTIE} remains prominent on this measure, averaging 403.8 citations per year, approximately 5.4 times the next-highest value of 74.9 for Huang and Xue~\cite{huang2014}. The list also includes highly cited convergence and methodological studies~\cite{guo2011convergence,huang2014}. Several recent entries address PMSM drives~\cite{tian2021,tian2023,qu2020,cao2023improved}, while others examine sensor-noise suppression~\cite{lakomy2021} and data-driven control validated on tower-crane systems~\cite{roman2021,roman2024}. These patterns describe topics represented among highly cited papers; they do not establish their prevalence across the full corpus. Global and local citation counts also differ for some entries: the load-forecasting paper~\cite{saxena2024intelligent}, for example, averages 55.5 citations per year but has no local citations, while the virtual-impedance study~\cite{wang2014virtual} averages 60.1 citations per year and has five local citations. Such differences show why the two citation measures are useful when interpreted together. The annual averages are lifetime averages, not measures of current citation trajectories, and recent papers have short observation periods. The table includes Bilal et al.~\cite{bilal2023}, which was retracted on March 2, 2026; its citation ranking should therefore be interpreted with that retraction in view.

\begin{table}[h]
    \centering
    \caption{The 15 documents with the highest annual citation rates.}
    \label{tab:top_citations_per_year}
    \resizebox{\textwidth}{!}{%
    \rowcolors{2}{white}{gray!10} 
    \begin{tabular}{llrrrrr}
    \hline
    \textbf{Authors} &
    \textbf{Title} &
    \textbf{Year} &
    \textbf{Ref.} &
    \textbf{GCS} &
    \textbf{LCS} &
    \textbf{CY} \\
    \hline
    Han J.
    & From PID to active disturbance rejection control
    & 2009
    & \cite{hanTIE}
    & 6,865 & 2,771  & 403.8 \\
    
    Huang Y.; Xue W.
    & Active disturbance rejection control: methodology and theoretical analysis
    & 2014
    & \cite{huang2014}
    & 899 & 490  & 74.9 \\
    
    Tian M.; et al.
    & Discrete-time repetitive control-based ADRC for current loop disturbances suppression of PMSM drives
    & 2022
    & \cite{tian2021}
    & 251 & 78  & 62.8 \\
    
    Guo B.-Z.; Zhao Z.-L.
    & On the convergence of an extended state observer for nonlinear systems with uncertainty
    & 2011
    & \cite{guo2011convergence}
    & 941 & 265  & 62.7 \\
    
    Wang X.; et al.
    & Virtual-impedance-based control for voltage-source and current-source converters
    & 2015
    & \cite{wang2014virtual}
    & 661 & 5  & 60.1 \\
    
    Saxena A.; et al.
    & Intelligent load forecasting and renewable energy integration for enhanced grid reliability
    & 2024
    & \cite{saxena2024intelligent}
    & 111 & 0 &  55.5 \\
    
    Tian M.; et al.
    & Adaptive active disturbance rejection control for uncertain current ripples suppression of PMSM drives
    & 2024
    & \cite{tian2023}
    & 109 & 32 &  54.5 \\
    
    Bilal H.; et al.
    & A practical study of active disturbance rejection control for rotary flexible joint robot manipulator [see \textit{Note}]
    & 2023
    & \cite{bilal2023}
    & 154 & 10 &  51.3 \\
    
    Roman R.-C.; et al.
    & Hybrid data-driven active disturbance rejection sliding mode control with tower crane systems validation
    & 2024
    & \cite{roman2024}
    & 100 & 7 &  50.0 \\
    
    Yao J.; Deng W.
    & Active disturbance rejection adaptive control of hydraulic servo systems
    & 2017
    & \cite{yao2017active}
    & 438 & 60 &  48.7 \\
    
    Roman R.-C.; et al.
    & Hybrid data-driven fuzzy active disturbance rejection control for tower crane systems
    & 2021
    & \cite{roman2021}
    & 241 & 20 &  48.2 \\
    
    Gao Z.
    & Active disturbance rejection control: a paradigm shift in feedback control system design
    & 2006
    & \cite{paradigm}
    & 956 & 585 &  47.8 \\
    
    Qu L.; et al.
    & Active-disturbance-rejection-based sliding-mode current control for permanent-magnet synchronous motors
    & 2021
    & \cite{qu2020}
    & 237 & 57 &  47.4 \\
    
    Lakomy K.; et al.
    & Active disturbance rejection control design with suppression of sensor noise effects in application to dc--dc buck power converter
    & 2022
    & \cite{lakomy2021}
    & 180 & 68 &  45.0 \\
    
    Cao H.; et al.
    & Improved ADRC with a cascade extended state observer based on quasi-generalized integrator for PMSM current disturbances attenuation
    & 2024
    & \cite{cao2023improved}
    & 83 & 30 &  41.5 \\
    \hline
    \end{tabular}%
    }
    \parbox{\textwidth}{\footnotesize
    \textit{Note:} Article \cite{wang2014virtual} is not on ADRC; its inclusion reflects the deliberate compromise in the search query between broad coverage and specificity.\\
    \textit{Note:} Article \cite{bilal2023} was retracted by the publisher on March 2nd, 2026; the full retraction note can be found on the publisher's website.    
    }
\end{table}

Table~\ref{tab:top_cited_references} shows that ADRC research draws on a widely shared conceptual and methodological foundation. Han's seminal paper~\cite{hanTIE} is cited by 35.8\% of the corpus, while Gao's scaling and bandwidth-parameterization study~\cite{gao2003scaling} is cited by 21.3\%. Their prominence reflects the visibility of both foundational ADRC concepts and practical controller-tuning methods. Four of the 15 most frequently cited references are not among the retrieved publications, including the second-ranked tuning study, Han's 2008 contribution~\cite{han2008active}, and the early alternative-paradigm paper~\cite{gao2001cdc}. This indicates that the cited knowledge base extends beyond the records captured by the retrieval strategy and makes cited-reference analysis a useful complement to rankings of documents within the corpus. The disturbance-observer overview~\cite{chen2015disturbance} also connects ADRC scholarship to the broader literature on disturbance estimation and compensation. References on convergence, stability, and methodology~\cite{guo2011convergence,zheng2007stability,huang2014} appear alongside work on power converters, engine control, MEMS gyroscopes, and practitioner-oriented implementation~\cite{sun2005dsp,xue2015,zheng2009mems,herbstMDPI}. Together, these references show that the corpus's citation foundations include theoretical analysis, tuning methods, and application studies.

\begin{table}[h]
    \centering
    \caption{The 15 most frequently cited references in the corpus.}
    \label{tab:top_cited_references}
    \resizebox{\textwidth}{!}{%
    \rowcolors{2}{white}{gray!10} 
    \begin{tabular}{llrrrrr}
    \hline
    \textbf{Authors} &
    \textbf{Title} &
    \textbf{Year} &
    \textbf{Ref.} &
    \textbf{LCS} &
    \textbf{Share} &
    \textbf{In corpus} \\
    \hline
    
    Han J.
    & From PID to active disturbance rejection control
    & 2009
    & \cite{hanTIE}
    & 2,771 & 35.8\% & Yes \\
    
    \textbf{Gao Z.}
    & \textbf{Scaling and bandwidth-parameterization based controller tuning}
    & \textbf{2003}
    & \cite{gao2003scaling}
    & \textbf{1,646} & \textbf{21.3\%} & \textbf{No} \\
    
    Gao Z.
    & Active disturbance rejection control: a paradigm shift in feedback control system design
    & 2006
    & \cite{paradigm}
    & 585 & 7.6\% & Yes \\
    
    Huang Y.; Xue W.
    & Active disturbance rejection control: methodology and theoretical analysis
    & 2014
    & \cite{huang2014}
    & 490 & 6.3\% & Yes \\
    
    \textbf{Han J.}
    & \textbf{Active disturbance rejection control technique: technique for estimating and compensating the uncertainties}
    & \textbf{2008}
    & \cite{han2008active}
    & \textbf{411} & \textbf{5.3\%} & \textbf{No} \\
    
    \textbf{Gao Z.; et al.}
    & \textbf{An alternative paradigm for control system design}
    & \textbf{2001}
    & \cite{gao2001cdc}
    & \textbf{304} & \textbf{3.9\%} & \textbf{No} \\
    
    \textbf{Chen W.-H.; et al.}
    & \textbf{Disturbance-observer-based control and related methods: an overview}
    & \textbf{2016}
    & \cite{chen2015disturbance}
    & \textbf{291} & \textbf{3.8\%} & \textbf{No} \\
    
    Guo B.-Z.; Zhao Z.-L.
    & On the convergence of an extended state observer for nonlinear systems with uncertainty
    & 2011
    & \cite{guo2011convergence}
    & 265 & 3.4\% & Yes \\
    
    Zheng Q.; et al.
    & On stability analysis of active disturbance rejection control for nonlinear time-varying plants with unknown dynamics
    & 2007
    & \cite{zheng2007stability}
    & 249 & 3.2\% & Yes \\
    
    Sun B.; Gao Z.
    & A DSP-based active disturbance rejection control design for a 1-kW H-bridge dc--dc power converter
    & 2005
    & \cite{sun2005dsp}
    & 201 & 2.6\% & Yes \\
    
    Xue W.; et al.
    & ADRC with adaptive extended state observer and its application to air-fuel ratio control in gasoline engines
    & 2015
    & \cite{xue2015}
    & 200 & 2.6\% & Yes \\
    
    Gao Z.
    & On the centrality of disturbance rejection in automatic control
    & 2014
    & \cite{gao2014centrality}
    & 196 & 2.5\% & Yes \\
    
    Zheng Q.; et al.
    & A practical approach to disturbance decoupling control
    & 2009
    & \cite{zheng2009}
    & 183 & 2.4\% & Yes \\
    
    Zheng Q.; et al.
    & Active disturbance rejection control for MEMS gyroscopes
    & 2009
    & \cite{zheng2009mems}
    & 173 & 2.2\% & Yes \\
    
    Herbst G.
    & A simulative study on active disturbance rejection control (ADRC) as a control tool for practitioners
    & 2013
    & \cite{herbstMDPI}
    & 165 & 2.1\% & Yes \\
    
    \hline
    \end{tabular}%
    }
    \parbox{\textwidth}{\footnotesize
    \textit{Note:} Publication \cite{han2008active} is a book in Chinese.
    }
\end{table}

\subsection{Publication distribution by source}
\label{sec:PublPerSource}

\begin{table}[htbp]
    \centering
    \caption{Bibliometric performance of the 15 most productive publication sources.}
    \label{tab:top_sources}
    \resizebox{\textwidth}{!}{%
    \rowcolors{2}{white}{gray!10} 
    \begin{tabular}{lrrrrrrrrrrrrrrrr}
    \hline
    \textbf{Source} &
    \textbf{TP} &
    \textbf{TP$_{\mathrm{frac}}$} &
    \textbf{TC} &
    \textbf{CPP} &
    \textbf{NCP} &
    \textbf{PCP} &
    \textbf{CCP} &
    \textbf{$h$} &
    \textbf{$g$} &
    \textbf{$i10$} &
    \textbf{$i100$} &
    \textbf{First} &
    \textbf{Last} &
    \textbf{NAY} &
    \textbf{PAY} &
    \textbf{Type} \\
    \hline
    Chinese Control Conference
    & 299 & 299.0 & 1,051 & 3.5 & 214 & 71.6 & 4.9 & 14 & 19 & 28 & 0 & 2012 & 2025 & 13 & 23.00 & Conference \\
    
    Lecture Notes in Electrical Engineering
    & 209 & 209.0 & 154 & 0.7 & 81 & 38.8 & 1.9 & 5 & 6 & 0 & 0 & 2012 & 2025 & 13 & 16.08 & Conference \\
    
    ISA Transactions
    & 158 & 158.0 & 8,600 & 54.4 & 151 & 95.6 & 57.0 & 52 & 89 & 119 & 21 & 2002 & 2025 & 16 & 9.88 & Journal \\
    
    IEEE Access
    & 151 & 151.0 & 2,721 & 18.0 & 143 & 94.7 & 19.0 & 30 & 41 & 91 & 1 & 2017 & 2025 & 9 & 16.78 & Journal \\
    
    IEEE Transactions on Industrial Electronics
    & 143 & 143.0 & 16,933 & 118.4 & 143 & 100.0 & 118.4 & 58 & 129 & 116 & 35 & 2001 & 2025 & 16 & 8.94 & Journal \\
    
    Journal of Physics: Conference Series
    & 104 & 104.0 & 140 & 1.3 & 48 & 46.2 & 2.9 & 6 & 8 & 2 & 0 & 2006 & 2025 & 9 & 11.56 & Conference \\
    
    Control Engineering Practice
    & 95 & 95.0 & 3,554 & 37.4 & 94 & 98.9 & 37.8 & 34 & 56 & 73 & 9 & 2002 & 2025 & 17 & 5.59 & Journal \\
    
    IFAC-PapersOnLine
    & 94 & 94.0 & 474 & 5.0 & 74 & 78.7 & 6.4 & 13 & 16 & 19 & 0 & 2015 & 2025 & 11 & 8.55 & Conference \\
    
    Energies
    & 91 & 91.0 & 1,214 & 13.3 & 88 & 96.7 & 13.8 & 18 & 28 & 51 & 1 & 2012 & 2025 & 12 & 7.58 & Journal \\
    
    American Control Conference
    & 87 & 87.0 & 2,320 & 26.7 & 81 & 93.1 & 28.6 & 20 & 46 & 46 & 1 & 2001 & 2024 & 22 & 3.95 & Conference \\
    
    IEEE Transactions on Power Electronics
    & 85 & 85.0 & 5,831 & 68.6 & 85 & 100.0 & 68.6 & 45 & 76 & 75 & 19 & 2003 & 2025 & 17 & 5.00 & Journal \\
    
    Electronics
    & 79 & 79.0 & 677 & 8.6 & 73 & 92.4 & 9.3 & 13 & 21 & 27 & 0 & 2018 & 2025 & 8 & 9.88 & Journal \\
    
    Proceedings of SPIE 
    & 76 & 76.0 & 58 & 0.8 & 16 & 21.1 & 3.6 & 5 & 6 & 1 & 0 & 2002 & 2025 & 15 & 5.07 & Conference \\
    
    Applied Sciences
    & 67 & 67.0 & 508 & 7.6 & 63 & 94.0 & 8.1 & 12 & 17 & 17 & 0 & 2016 & 2025 & 10 & 6.70 & Journal \\
    
    Mathematical Problems in Engineering
    & 61 & 61.0 & 730 & 12.0 & 60 & 98.4 & 12.2 & 16 & 23 & 24 & 0 & 2013 & 2024 & 11 & 5.55 & Journal \\
    \hline
    \end{tabular}%
    }
\end{table}

Table~\ref{tab:top_sources} reveals a marked distinction between publication productivity and citation influence in ADRC research. The 15 most productive sources account for 1,799 publications (23.25\% of the corpus) and 44,965 citations (39.79\%), demonstrating their disproportionate contribution to accumulated citation impact. The Chinese Control Conference and Lecture Notes in Electrical Engineering lead by publication volume, with 299 and 209 publications, respectively, but average only 3.5 and 0.7 citations per publication. Conversely, IEEE Transactions on Industrial Electronics, IEEE Transactions on Power Electronics, and ISA Transactions together contain 386 publications (4.99\%) but attract 31,364 citations (27.75\%). Their respective $h$-indices of 58, 45, and 52, together with the fact that all publications in the two IEEE journals have been cited, indicate citation uptake across substantial bodies of work, extending beyond a few exceptionally cited papers. This distribution suggests complementary publication distribution roles: conferences provide prominent channels for communication within the research community, while several specialist journals host a more extensively cited research record. Nevertheless, the American Control Conference averages 26.7 citations per publication, showing that substantial citation influence also occurs in conference proceedings. The prominence of control, industrial electronics, power electronics, and energy outlets further suggests strong connections between ADRC methodology and engineering applications, although source titles alone cannot establish specific research themes or interdisciplinarity. 

Bradford classification, shown in Table~\ref{tab:Bradford}, ranks sources by their publication output and groups them into zones that each contribute approximately equal shares of publications; zones contain progressively more sources as productivity decreases \cite{bradford1934sources}.
In the table, the first zone identifies a compact productivity core: 35 sources (1.8\% of named sources) contribute approximately one-third of publications, whereas 1,708 peripheral sources (86.2\%) contribute a comparable share. This pattern reflects recurrent publication in a small set of outlets combined with diffusion across many less frequently represented sources, with separate conference-edition titles contributing to the observed dispersion. These zones describe publication concentration rather than intellectual centrality: identifying foundational contributions requires complementary citation or co-citation analysis, and peripheral placement does not imply low scientific quality. Citation comparisons also depend on publication age, document type, and citation practices; consequently, the source results alone cannot establish differences in research quality, recent growth, or thematic evolution.

\begin{table}[htbp]
    \centering
    \caption{Bradford zone classification of publication sources.}
    \label{tab:Bradford}
    \setlength{\tabcolsep}{5pt}
    \resizebox{.8\textwidth}{!}{%
    \rowcolors{2}{white}{gray!10} 
    \begin{tabular}{p{1.8cm}p{7.6cm}rrr}
        \hline
        \textbf{Zone} &
        \textbf{Sources (examples, descending frequency)} &
        \textbf{Sources} &
        \textbf{Publications} &
        \textbf{Share} \\
        \hline
        Core &
        Chinese Control Conference;
        Lecture Notes in Electrical Engineering;
        ISA Transactions; IEEE Access;
        IEEE Transactions on Industrial Electronics;
        Journal of Physics: Conference Series;
        Control Engineering Practice; Energies
        & 35 & 2,596 & 33.6\% \\

        Middle &
        ACM International Conference Proceeding Series;
        Machines; Measurement and Control;
        IEEE Journal of Emerging and Selected Topics in
        Power Electronics;
        IEEE Conference on Decision
        and Control; Automatica
        & 239 & 2,559 & 33.1\% \\

        Peripheral &
        Aeronautical Journal; Alexandria Engineering Journal;
        Applied Mathematics and Computation; Applied Optics;
        ARPN Journal of Engineering and Applied Sciences;
        Chaos, Solitons and Fractals
        & 1,708 & 2,577 & 33.3\% \\
        \hline
        Total & & 1,982 & 7,732 & 100\% \\
        \hline
    \end{tabular}%
    }
    \parbox{\textwidth}{\footnotesize
    \textit{Note:} Five records without a source title were excluded (see Table~\ref{tab:metadata_completeness}), hence the publication sum is 7,732, not the corpus size 7,737.
    }
\end{table}

\subsection{Publication distribution by document type}
\label{sec:PublPerType}

\begin{figure*}[pos=htbp]
    \centering
    \begin{subfigure}[t]{.575\textwidth}
        \centering
        \includegraphics[width=\columnwidth]{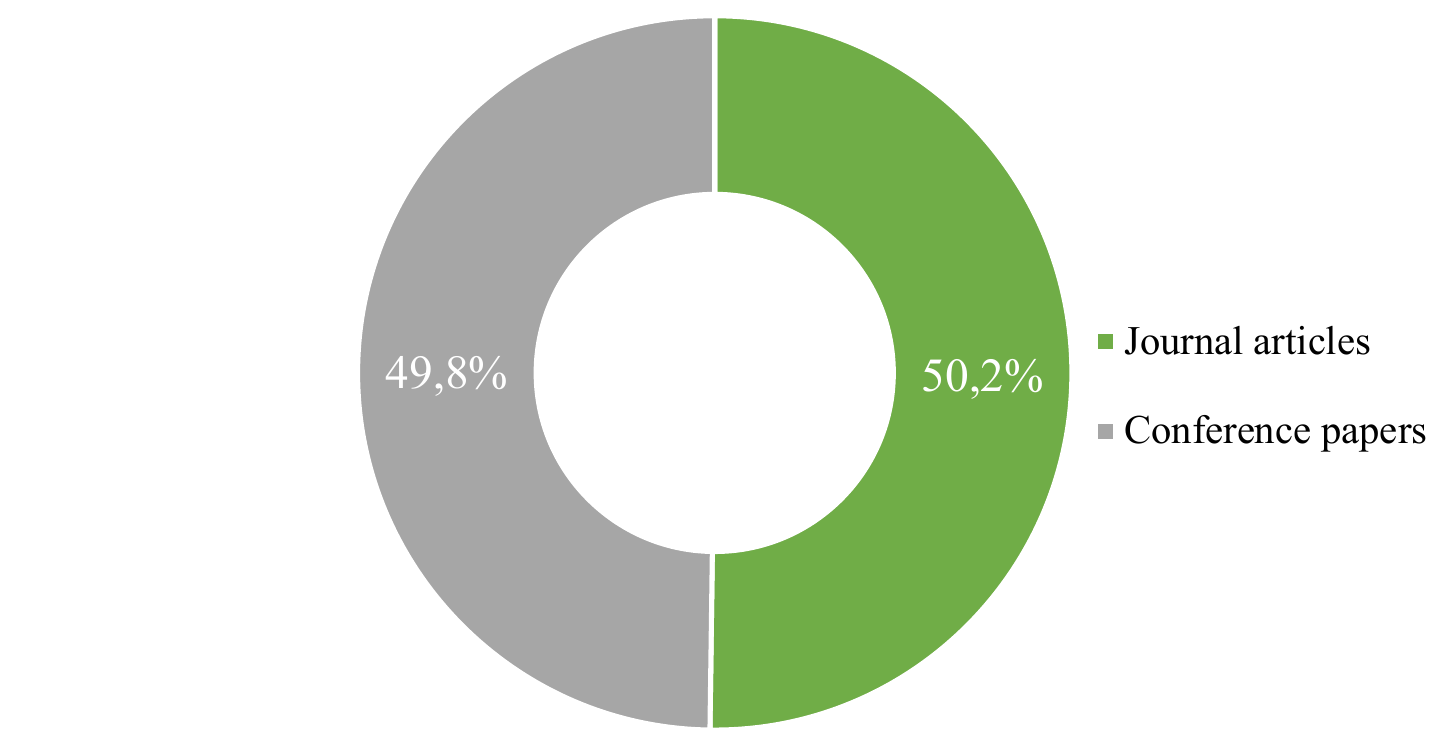}
        \caption{Period 2001-2025}
        \label{fig:publicationsPerTypeAll}
    \end{subfigure}\\
    \begin{subfigure}[t]{.25\textwidth}
        \centering
        \includegraphics[width=\columnwidth]{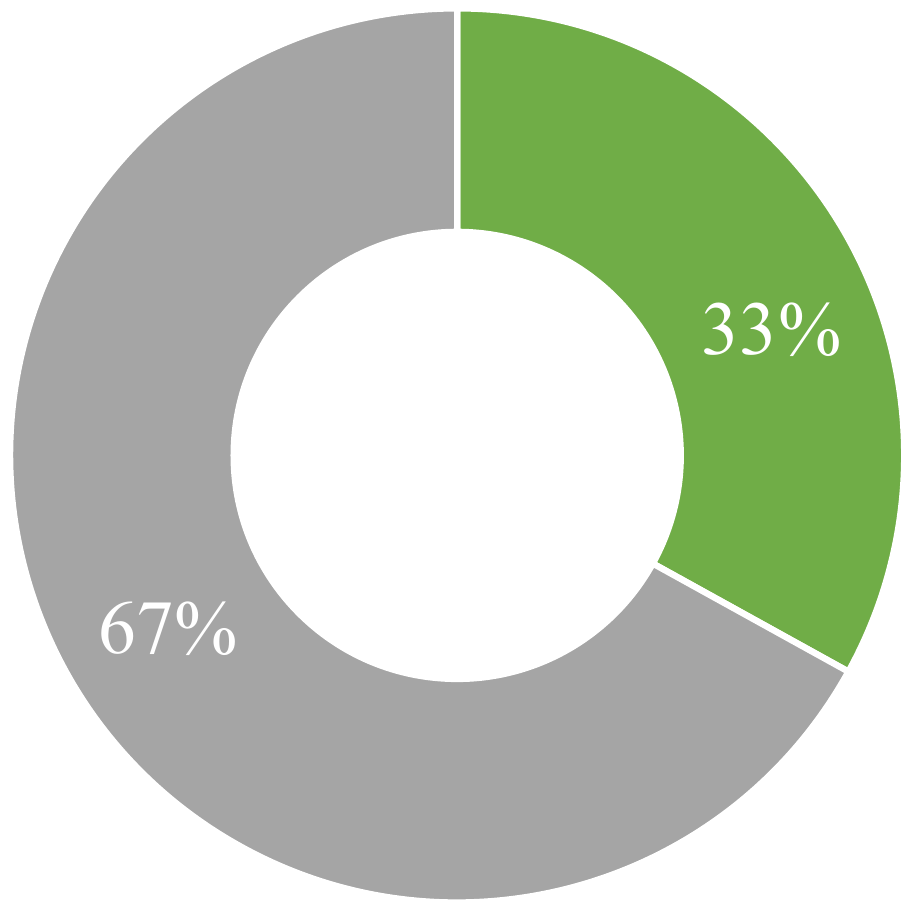}
        \caption{Period 2001-2009}
        \label{fig:publicationsPerTypeFirst10Y}
    \end{subfigure}
    ~~
    \begin{subfigure}[t]{.25\textwidth}
        \centering
        \includegraphics[width=\columnwidth]{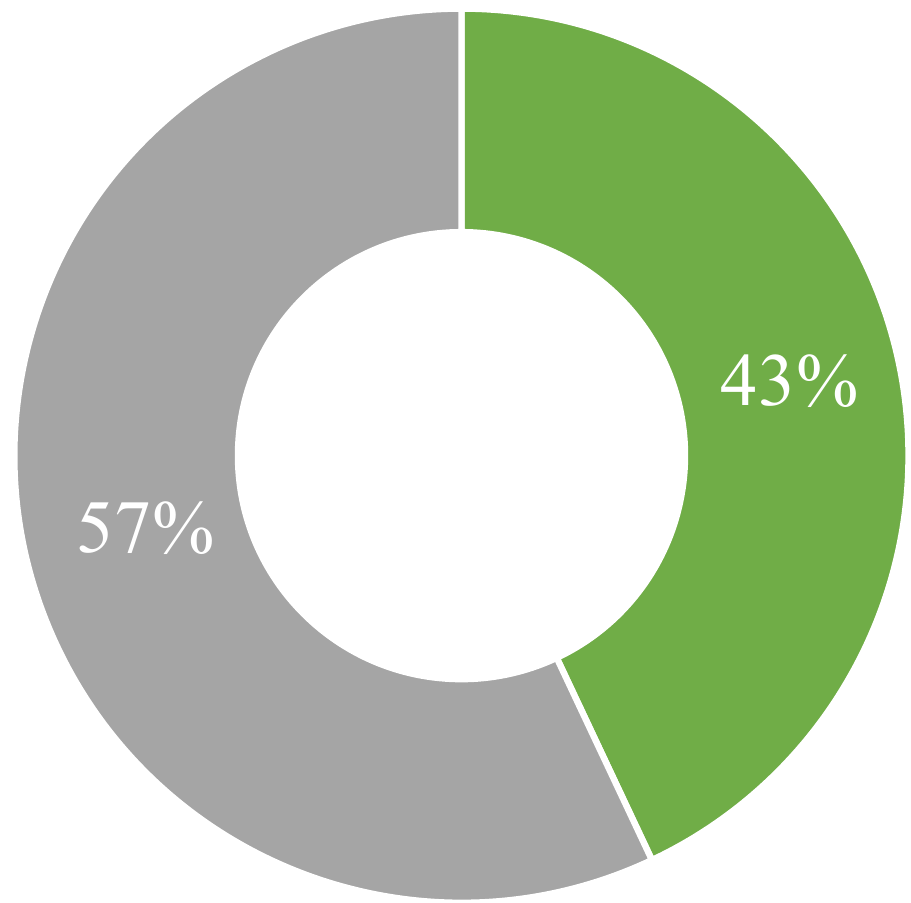}
        \caption{Period 2010-2020}
        \label{fig_publicationsPerTypeMiddle10Y}
    \end{subfigure}
    ~~
    \begin{subfigure}[t]{.25\textwidth}
        \centering
        \includegraphics[width=\columnwidth]{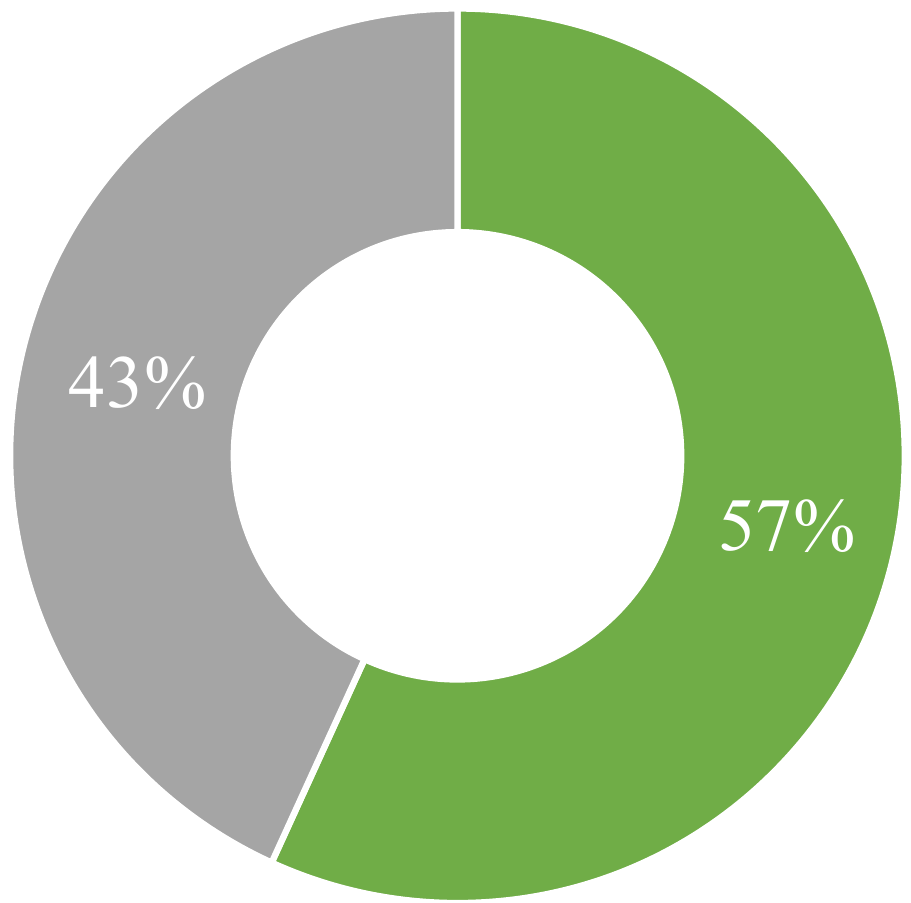}
        \caption{Period 2021-2025}
        \label{fig:publicationsPerTypeLast5Y}
    \end{subfigure}    
    \caption{Publications per type, with overall corpus timeline (a) and temporal evolution (b-d).}
    \label{fig:publicationsPerType}
\end{figure*}

The distribution of document types provides insight into the maturity, research focus, and publication patterns of a field. A high proportion of journal articles typically reflects mature, polished research that includes theory, methods, simulations, or experimental validation, indicating that the work has progressed beyond early-stage or preliminary studies. Conversely, a high proportion of conference papers is common in engineering and control fields, where rapid diffusion of emerging ideas and early-stage applications is important. Figure~\ref{fig:publicationsPerType} shows that ADRC research is published almost equally through journal articles (3,885 publications; 50.21\%) and conference papers (3,852; 49.79\%). This balanced distribution suggests that ADRC research is both mature, supporting rigorous journal publications, and dynamic, with new ideas actively shared through conferences. At the same time, this aggregate balance conceals a substantial temporal shift. For historical comparison, the study period is divided into:
\begin{itemize}
    \item formative phase (2001--2009), encompassing the influential contributions of Gao and Han~\citep{paradigm,hanTIE};
    \item consolidation and expansion phase (2010--2020);
    \item recent phase (2021--2025).
\end{itemize}

The journal article share increases from 33.04\% in the first period to 42.98\% in the second and 56.83\% in the third, representing a rise of 23.79 percentage points. Accordingly, conference papers dominate the first two periods, whereas journal articles become the principal publication type in the most recent period. Accounting for the unequal period lengths further clarifies this transition: average annual journal output increases from 121.8 publications in 2010--2020 to 486.8 in 2021--2025, while conference output also grows, from 161.6 to 369.8 publications per year. Conferences therefore remain a substantial and expanding publication channel alongside the faster growth of journal articles. Moreover, the final five years contribute 55.36\% of all documents, meaning that the overall distribution is strongly influenced by recent publication practices. Viewed through a scientometric lens, these trends point toward increasing consolidation of ADRC research and the growing importance of journal outlets within its dissemination structure. This trend also indicates the field’s growing maturity, with research increasingly producing validated, high-impact studies and reflecting its recognition within the research community. 
However, document types alone do not establish research quality, citation impact, or the extent of theoretical development and experimental validation.


\subsection{Publication distribution by subject area}
\label{sec:PublPerSubj}

\begin{figure*}[pos=htbp]
    \centering
    \begin{subfigure}[t]{.6\textwidth}
        \centering
        \includegraphics[width=\columnwidth]{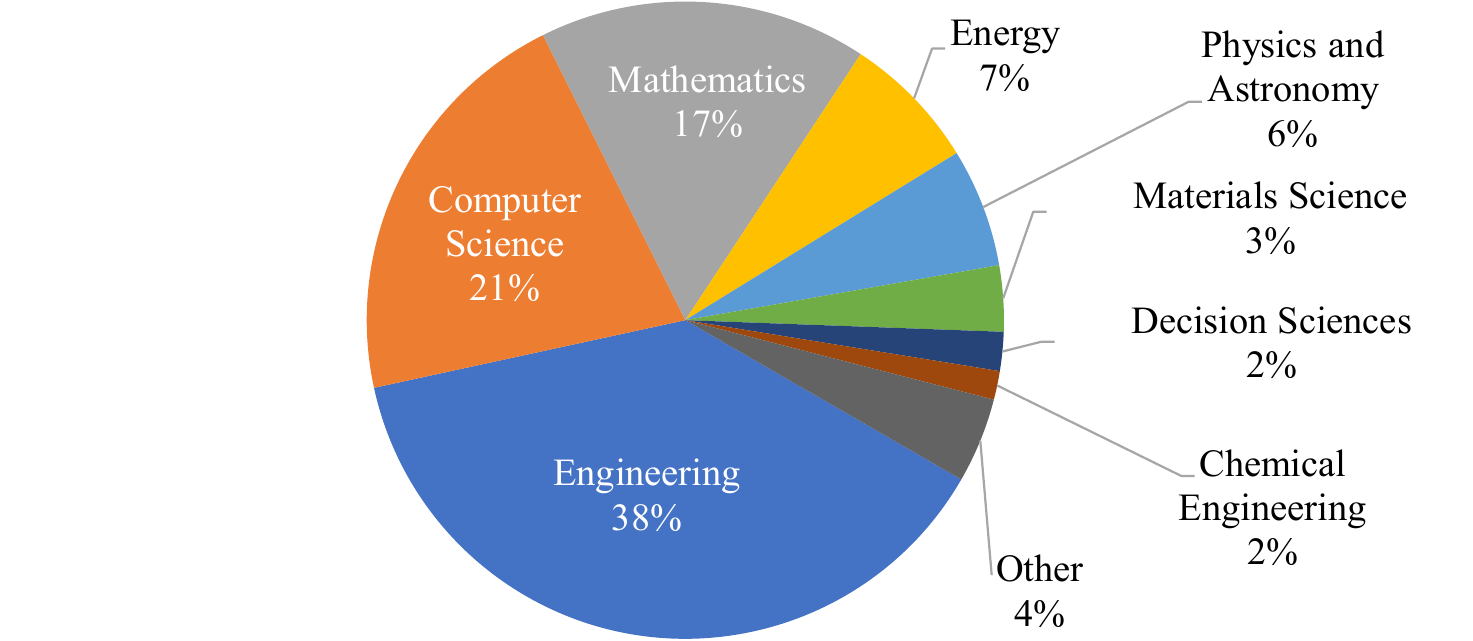}
        \caption{Period 2001-2025}
        \label{fig:publicationsPerSubject}
    \end{subfigure}\\
    \begin{subfigure}[t]{.25\textwidth}
        \centering
        \includegraphics[width=\columnwidth]{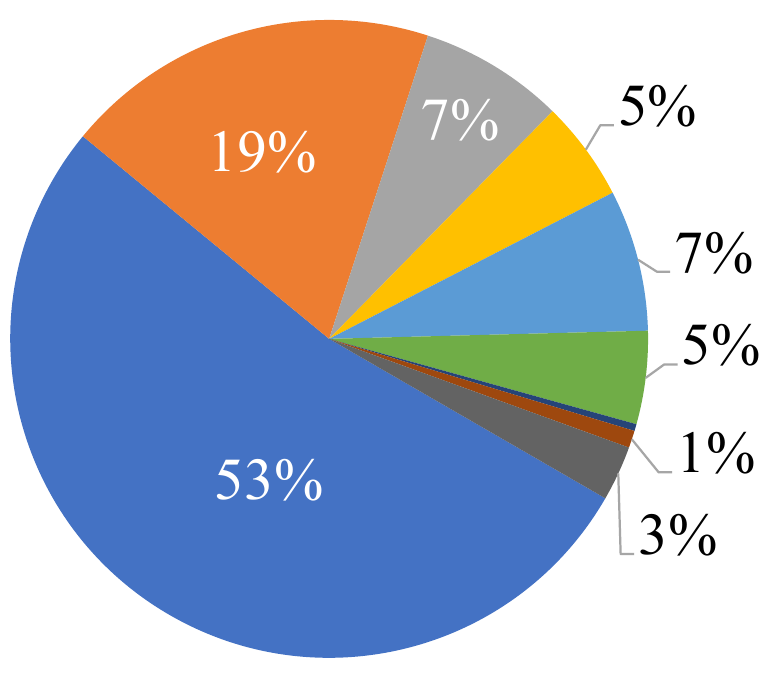}
        \caption{Period 2001-2009}
        \label{fig:publicationsPerSubjectFirst10Y}
    \end{subfigure}
    ~~
    \begin{subfigure}[t]{.25\textwidth}
        \centering
        \includegraphics[width=\columnwidth]{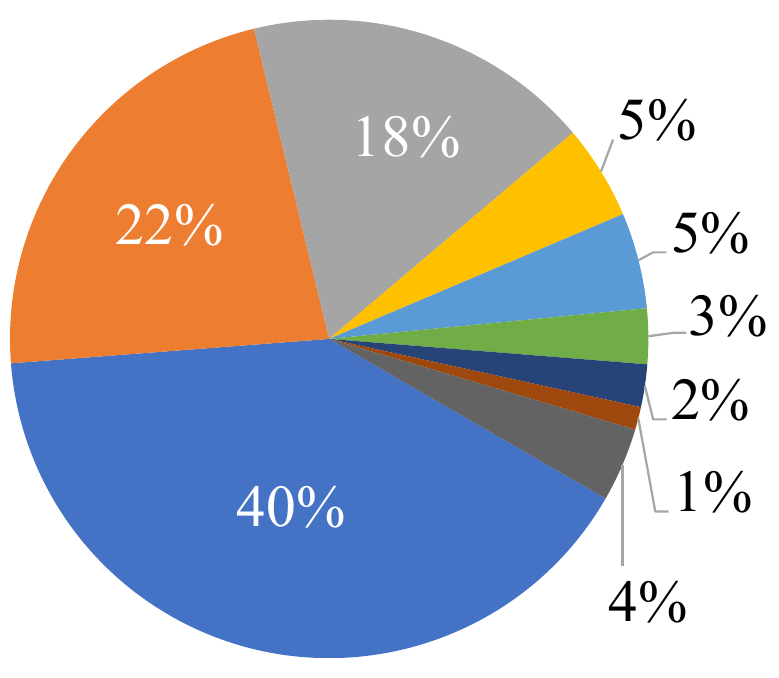}
        \caption{Period 2010-2020}
        \label{fig:fig_publicationsPerSubjectMiddle10Y}
    \end{subfigure}
    ~~
    \begin{subfigure}[t]{.25\textwidth}
        \centering
        \includegraphics[width=\columnwidth]{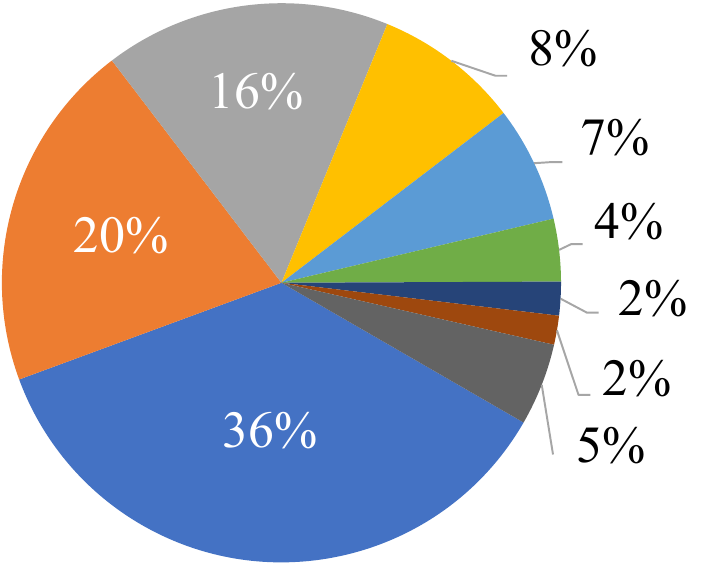}
        \caption{Period 2021-2025}
        \label{fig:publicationsPerSubjectLast5Y}
    \end{subfigure}    
    \caption{Publications per subject, with overall time line (a) and temporal evolution (b-d).}
    \label{fig:publicationsPerSubjectTemporal}
\end{figure*}

The subject-area distribution in Fig.~\ref{fig:publicationsPerSubjectTemporal}, based on ASJC (All Science Journal Classification), characterizes ADRC as a field with a persistent engineering core and an increasingly diversified disciplinary profile. Over 2001--2025, Engineering accounts for 38\% of the reported distribution, followed by Computer Science (21\%) and Mathematics (17\%), demonstrating the close interaction between engineering problems, computational methods, and mathematical foundations. Engineering's share decreases from 53\% in 2001--2009 to 40\% in 2010--2020 and 36\% in 2021--2025, indicating reduced disciplinary concentration rather than necessarily declining engineering output. However, this evolution should not be interpreted as a straightforward transition away from theoretical research: Mathematics increases from 7\% in the formative period to 18\% during consolidation and remains substantial at 16\% in the latest period. Computer Science likewise maintains a sizeable presence, with shares of 19\%, 22\%, and 20\%, suggesting sustained computational involvement rather than a continuously increasing relative contribution. Diversification beyond these three principal disciplines becomes particularly evident in 2021--2025, when their combined share falls to 72\%, compared with 80\% in 2010--2020. Energy exhibits a notable increase from 5\% in both earlier periods to 8\% in the latest period, identifying energy-related research as an increasingly prominent component of the ADRC literature. The accompanying representation of Physics and Astronomy, Materials Science, Chemical Engineering, and Decision Sciences further supports a widening disciplinary reach. From a scientometric perspective, these patterns are consistent with the diffusion of ADRC across broader research settings while retaining its mathematical and computational foundations. Nevertheless, subject-area classifications alone cannot establish a shift from theoretical development to practical deployment or demonstrate increased adoption of artificial intelligence; such interpretations require complementary evidence from publication content or keyword analysis.

\subsection{International cooperation analysis}
\label{sec:InternCooper}

\begin{figure}[pos=htbp]
    \centering
    \includegraphics[width=.8\columnwidth]{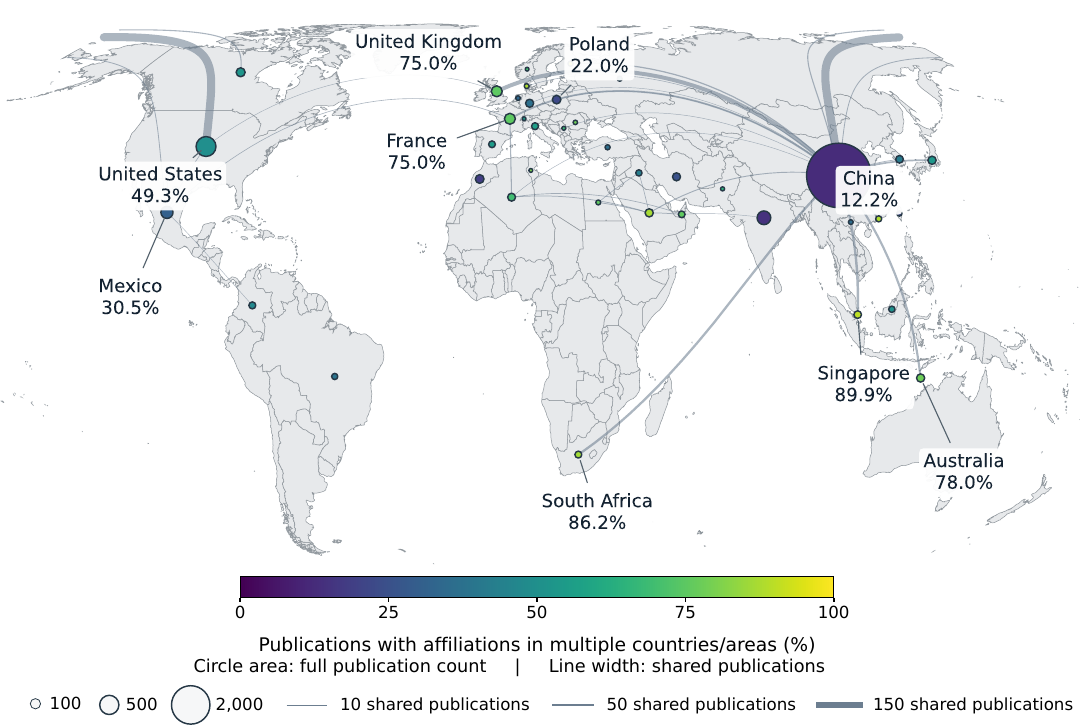}
    \caption{International collaboration of most contributing countries (nodes: TP $\geq$ 20; links: shared publications $\geq$ 10).}
    \label{fig:geographic_collaboration}
\end{figure}

The geographical distribution and international collaboration patterns of most contributing countries in Fig.~\ref{fig:geographic_collaboration} reveal a geographically extensive but strongly asymmetric structure of ADRC research, with China occupying a dominant position in both publication output and cross-border collaboration. 

Of the 7,737 publications in the corpus, 7,726 had usable country/area assignments and were included in this collaboration analysis; the remaining 11 were excluded because their geographic affiliations could not be determined - see Table~\ref{tab:metadata_completeness}. Among the included publications, 1,128 (14.6\%) involve multiple countries/areas, indicating that most research output originates within individual national or territorial affiliation systems. China accounts for the majority of publications and contributes the largest absolute number of internationally connected publications (689), participating in 61.1\% of all multi-country/area publications, although these represent only 12.2\% of its own output. This combination suggests that an extensive domestic research base underpins China's central position in the international ADRC network. The strongest bilateral relationships connect China with the USA (184 shared publications) and the UK (90), further demonstrating its role as a major collaboration hub. Despite their smaller publication volumes, several other contributors exhibit a substantially stronger relative orientation towards international partnerships: internationally connected publications account for 49.3\% of output in the USA, 75.0\% in both France and the UK, 89.9\% in Singapore, and 78.0\% in Australia. Contributions from India, Mexico, and Poland further demonstrate the presence of research communities beyond the dominant centres, with Mexico and Poland exhibiting international collaboration shares of 30.5\% and 22.0\%, respectively, and China serving as their largest partner by shared publication count. 

Taken together, these findings support an interpretation of ADRC as an internationally distributed research field combining a concentrated centre of publication activity and collaboration in China with dispersed regional research communities. The distinction between absolute output and relative international connectedness also shows that countries contribute differently to the field's global structure, with the largest producer sustaining predominantly domestic activity while several smaller contributors participate extensively through cross-border partnerships.


\subsection{Co-authorship network}
\label{sec:CoauthNetw}

\begin{figure}[pos=htbp]
    \centering
    \includegraphics[width=.7\linewidth]{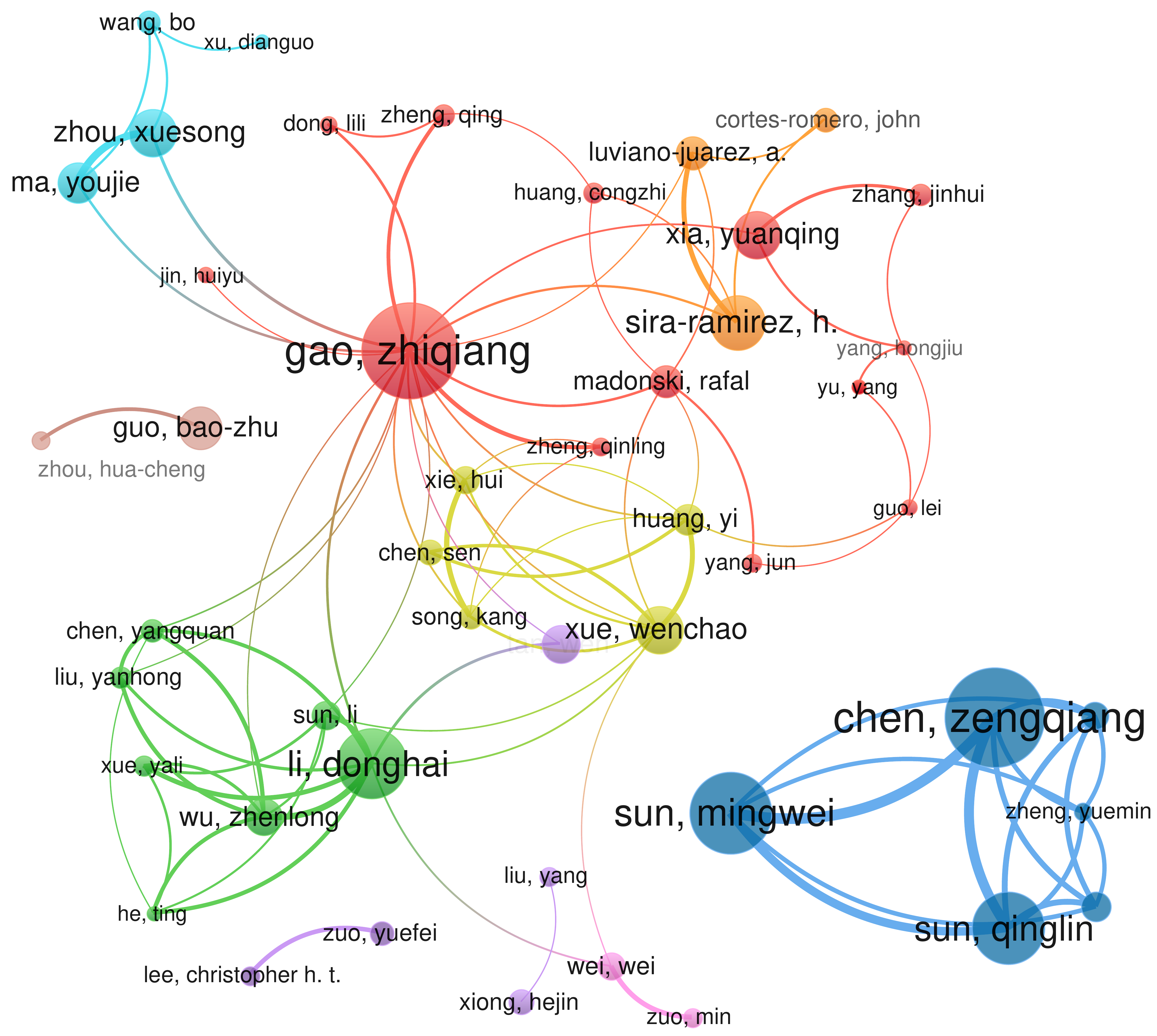}
    \caption{Author co-authorship network (image generated with VOSviewer).}
    \label{fig:CoauthorshipUnitAuthor}
\end{figure}

The author co-authorship network in Fig.~\ref{fig:CoauthorshipUnitAuthor} reveals a collaborative structure organized around several prominent researchers and distinguishable research groups. In the VOSviewer network, each circle represents an author, and its size is proportional to the number of documents attributed to that author\footnote{Authors without a direct line may still be connected through other authors. The size and color encodings depend on the settings selected for the visualization.}. The color of a circle indicates the cluster to which the author was assigned; colors distinguish clusters but do not represent a ranking or a specific research topic. Lines connect authors who co-authored at least one document in the displayed network, and thicker lines indicate stronger co-authorship links. The distance between authors provides an approximate indication of their relatedness: authors with stronger co-authorship links tend to appear closer together. The positions along the horizontal and vertical axes have no independent meaning.

Here, Z.~Gao occupies a visibly well-connected position, with links extending across multiple clusters, suggesting a connecting role between otherwise more localized collaborative circles. The groups associated with D.~Li and Z.~Wu, W.~Xue and Y.~Huang, H.~Sira-Ramirez and A.~Luviano-Juarez illustrate the coexistence of several centers of collaborative activity within the larger connected component. In contrast, the cluster dominated by Z.~Chen and M.~Sun exhibits strong internal connections but no visible links to the main component, indicating that substantial research activity can develop within comparatively self-contained teams. This distinction highlights that prominence within a research group and connectivity across the wider field represent different dimensions of scientific participation. The comparatively thick links within several clusters indicate repeated co-publication among particular author pairs, whereas the thinner connections between clusters suggest more selective collaboration across group boundaries. Connections involving R.~Madonski, H.~Sira-Ramirez, and J.~Cortes-Romero additionally illustrate the international reach of the network, with affiliations in the underlying corpus identifying participation from Poland, Mexico, and Colombia.

Overall, the map suggests that ADRC research combines concentrated collaboration within established groups with connections across several research communities, providing potential pathways for exchanging methods and expertise. However, these conclusions apply to the displayed authors and links: apparent separation does not establish intellectual isolation, and co-authorship clusters alone do not demonstrate distinct thematic specializations or differences in citation influence.

\subsection{Co-citation network of authors}
\label{sec:CoCitNetwAuthors}

\begin{figure}[pos=htbp]
    \centering
    \includegraphics[width=\linewidth]{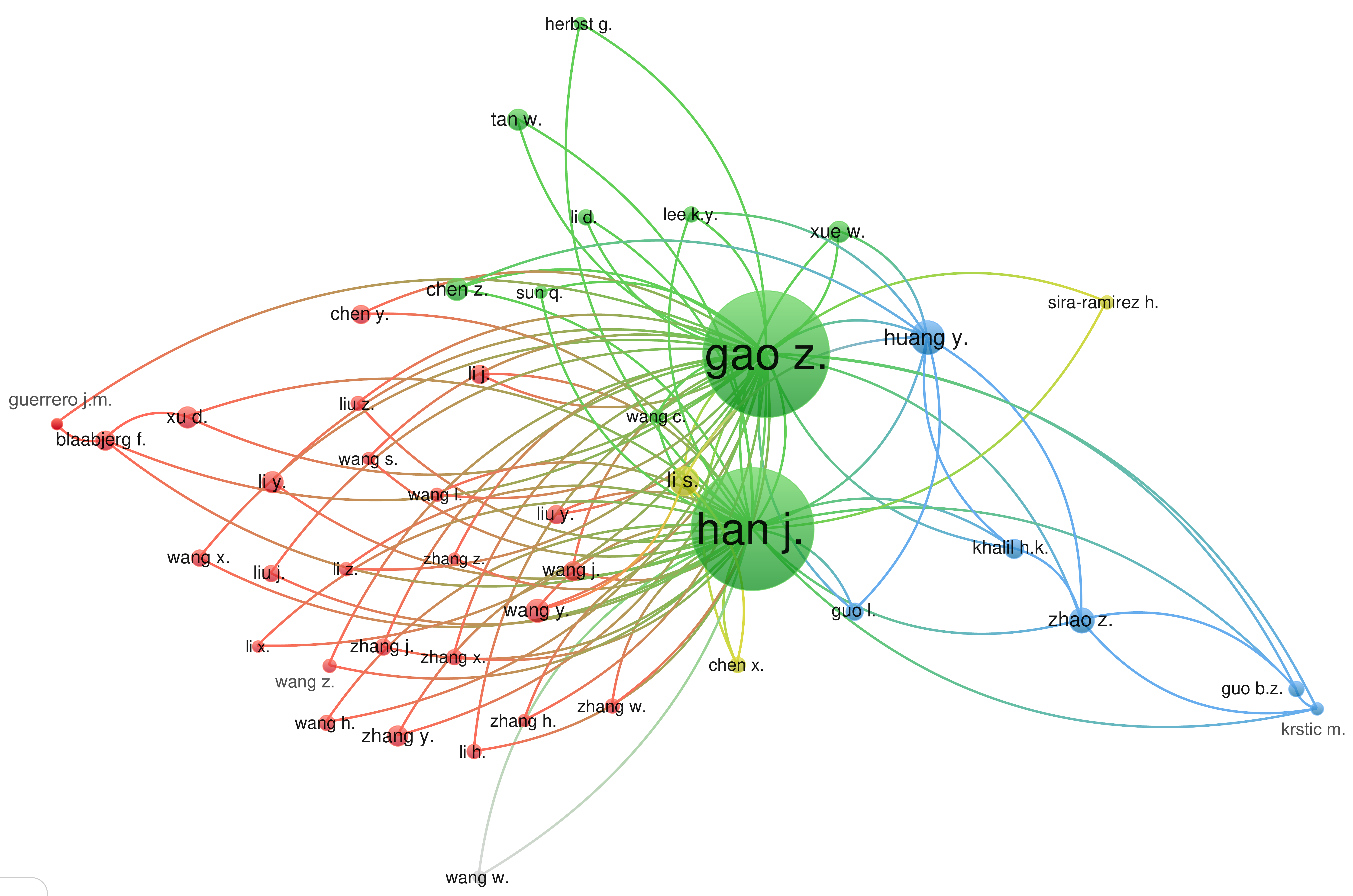}
    \caption{Co-citation analysis (unit: authors; image generated with VOSviewer).}
    \label{fig:fig_cocitation_testUnitAuthor}
\end{figure}

The author co-citation network in Fig.~\ref{fig:fig_cocitation_testUnitAuthor} reveals the intellectual structure of ADRC research through the relationships between authors whose works are cited together. In the co-citation network, each node represents a cited author. The node size represents the number of citations to that author in the analyzed corpus\footnote{Nodes are cited authors, who need not all be ADRC researchers. An author can appear because papers in the corpus cite that author’s work alongside other references}. A link between two authors indicates that they were cited together by one or more publications in the corpus; thicker links represent stronger co-citation relationships, meaning that the authors were cited together more often. Node colors identify clusters of authors who are relatively often cited together. These colors distinguish clusters but do not, by themselves, indicate a specific topic or a ranking. The distance between two authors approximately reflects the strength of their co-citation relationship: authors with stronger links tend to appear closer together. Distance is a visual guide rather than a precise measure, and the horizontal and vertical positions have no independent meaning.

Here, four clusters are distinguishable, organized around a prominent shared core represented by Z.~Gao and J.~Han. Their visual prominence and extensive connections across clusters indicate that their contributions constitute common intellectual foundations for several interconnected strands of ADRC research. The green cluster encompasses these central figures alongside authors such as W.~Tan, G.~Herbst, and W.~Xue, while the red cluster contains numerous smaller nodes connected to this foundational core. This configuration suggests that a broad range of cited contributions draws on a relatively concentrated set of shared intellectual influences. The blue cluster, including Y.~Huang, H.~K.~Khalil, L.~Guo, B.~Z.~Guo, and M.~Krstic, exhibits a differentiated co-citation pattern while retaining connections to the central authors. 
Interestingly, in the author co-citation map, H.~Khalil and M.~Krstic appear as cited authors, not necessarily as authors of ADRC publications. Their inclusion reflects citations to their broader contributions to nonlinear control, observers, and related methods in papers within the ADRC corpus; their links indicate that they are cited alongside other authors.
A smaller yellow cluster, containing S.~Li, X.~Chen, and H.~Sira-Ramirez, provides further evidence of differentiation within the field's reference base. Nevertheless, the numerous connections between clusters suggest substantial overlap in the literature underpinning these groupings. Overall, the network characterizes ADRC as a field combining concentrated foundational influence with several interconnected citation communities, providing evidence of intellectual cohesion alongside diversity in the knowledge drawn upon by its researchers.

\subsection{Co-citation network of sources}
\label{sec:CoCitNetwSources}

\begin{figure}[pos=htbp]
    \centering
    \includegraphics[width=\linewidth]{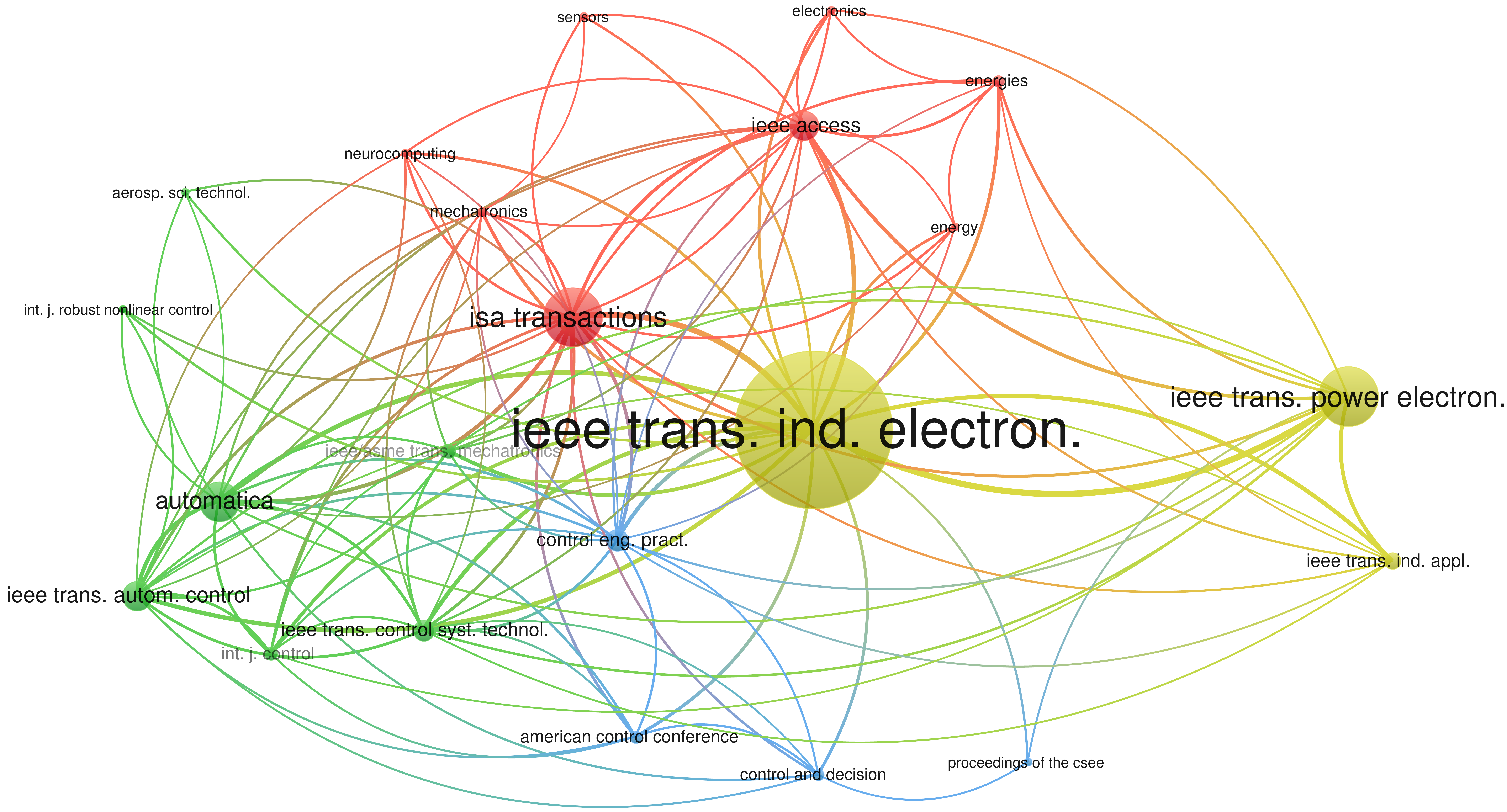}
    \caption{Co-citation analysis (unit: source; image generated with VOSviewer).}
    \label{fig:fig_cocitation_testUnitSource}
\end{figure}

The source co-citation network is presented in Fig.~\ref{fig:fig_cocitation_testUnitSource}. In this case, each node represents a journal or conference source cited by publications in the corpus. The size of a node represents the number of citations to that source, provided that citation count was selected as the node weight in VOSviewer. A link between two sources indicates that they were cited together by one or more publications in the corpus; thicker links represent stronger co-citation relationships, meaning that the sources were cited together more often. Node colors identify clusters of sources that are relatively often cited together.

The co-citation analysis reveals four interconnected clusters of publication venues whose works are jointly cited within the ADRC corpus. \textit{IEEE Transactions on Industrial Electronics} occupies a particularly prominent position, displaying the largest node and extensive connections across clusters, suggesting its importance as a shared reference source for several research strands. Its grouping with \textit{IEEE Transactions on Power Electronics} and \textit{IEEE Transactions on Industry Applications} in the yellow cluster highlights a substantial industrial and electrical-engineering component in the field's intellectual foundations. The green cluster includes \textit{Automatica}, \textit{IEEE Transactions on Automatic Control}, \textit{International Journal of Robust and Nonlinear Control}, and related venues, indicating a complementary knowledge base grounded in control theory, methodological development, and control-system design. The red cluster brings together \textit{ISA Transactions}, \textit{IEEE Access}, \textit{Mechatronics}, \textit{Neurocomputing}, and several energy and electronics journals, suggesting connections across a broader range of applied engineering and computational research. The smaller blue cluster includes \textit{Control Engineering Practice}, the \textit{American Control Conference}, and additional control and electrical-engineering sources. Although these groupings identify differentiated citation communities, their numerous interconnections indicate substantial overlap in the literature supporting ADRC research. Overall, the network suggests that the field draws on an integrated knowledge base connecting theoretical control research with industrial implementation, particularly in electrical and energy-related applications. These findings characterize the sources of shared intellectual influence within the corpus, complementing the analysis of publication output across venues.

\subsection{Keyword frequencies and temporal trends}
\label{sec:KeywordCooccur}


The analysis focuses on author keywords to examine the concepts that researchers themselves use to characterize their work, without combining them with database-assigned index keywords. Table~\ref{tab:top_keywords} shows that \emph{active disturbance rejection control} is the most frequent author keyword (3,559 documents; 46.00\%), followed by \emph{extended state observer} (830; 10.73\%) and \emph{linear active disturbance rejection control} (714; 9.23\%). The remaining frequently used terms cover controller formulations and methods, including sliding mode, PID, adaptive, and model predictive control, as well as application topics such as permanent magnet synchronous motors, quadrotors, attitude control, and load frequency control. These frequencies describe the prominence of individual terms; they do not show whether or how often particular terms occur together.

\begin{figure}[pos=htbp]
    \centering
    \includegraphics[width=.75\linewidth]{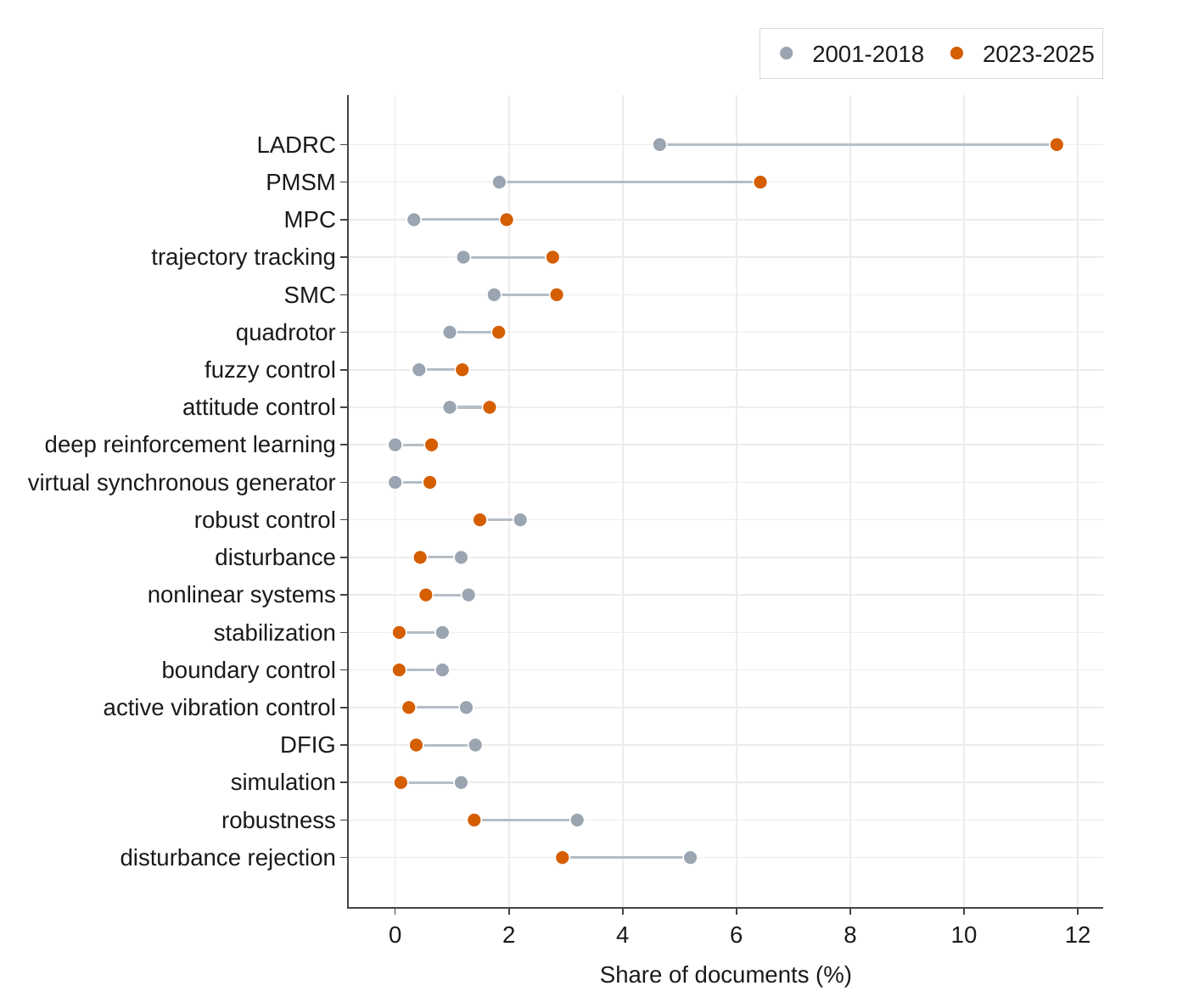}
    \caption{Emerging and declining author keywords, 2001-2018 vs 2023-2025.}
    \label{fig:emergingDecliningAuthorKeywords}
\end{figure}

\begin{figure}[pos=htbp]
    \centering
    \includegraphics[width=.85\linewidth]{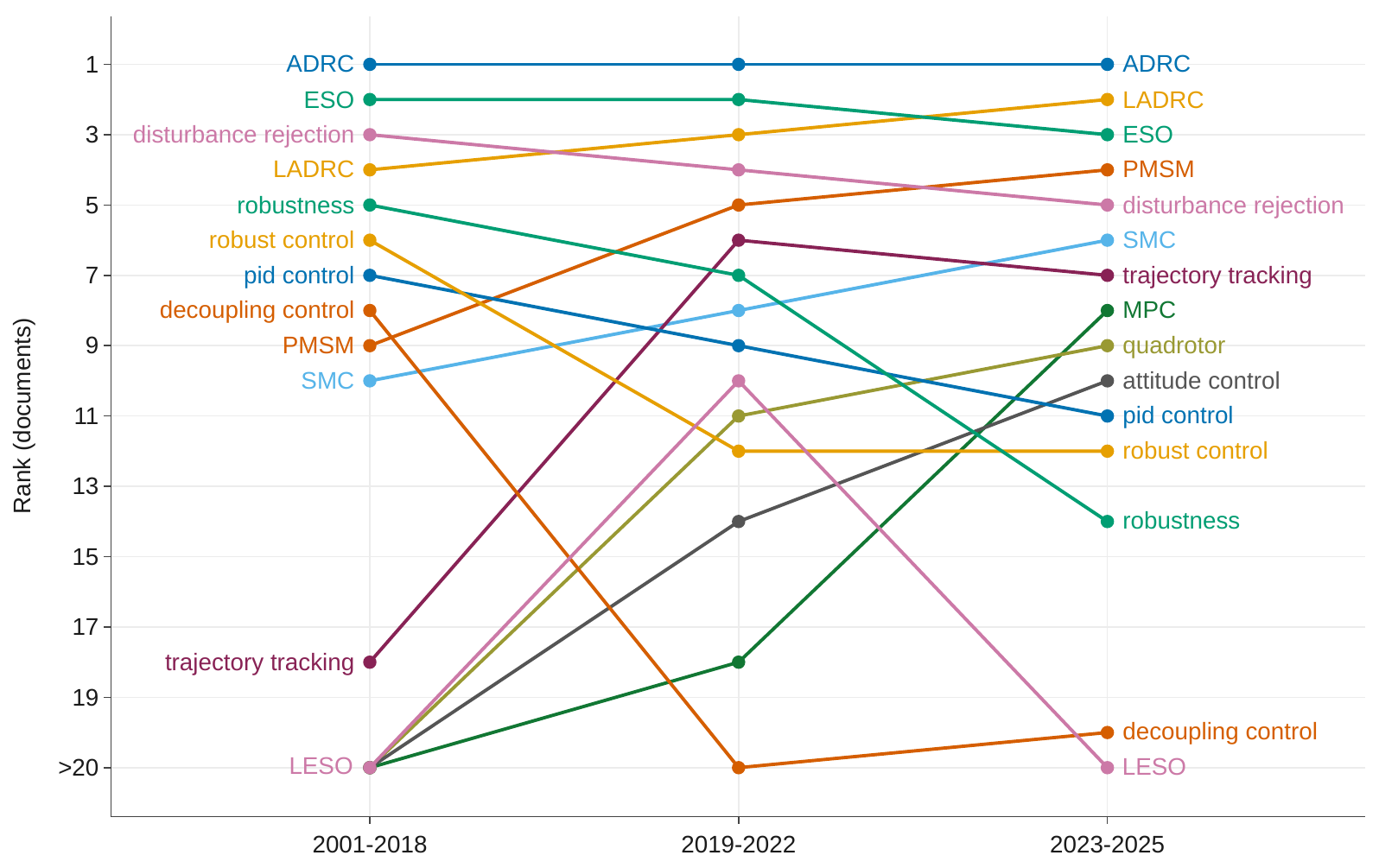}
    \caption{Author keywords rank in selected time periods.}
    \label{fig:emergingDecliningAuthorKeywordsPeriods}
\end{figure}

Figures~\ref{fig:emergingDecliningAuthorKeywords} and~\ref{fig:emergingDecliningAuthorKeywordsPeriods} compare author-keyword prevalence across three periods: 2001--2018, 2019--2022, and 2023--2025. The periods were selected to contain roughly comparable numbers of publications, although the latest period includes a somewhat larger share of the corpus. The keyword \emph{active disturbance rejection control} is excluded from the figure \ref{fig:emergingDecliningAuthorKeywords} for the sake of figure clarity and because it was used in the Scopus search query and is therefore expected to be prominent. Its share nevertheless increased from 42.5\% of documents in 2001--2018 to 46.5\% in 2023--2025.

Among the other keywords, the share of documents containing \emph{linear ADRC} (LADRC), \emph{permanent magnet synchronous motor} (PMSM), and \emph{model predictive control} (MPC) increased from approximately 4.7\%, 1.8\%, and 0.3\%, respectively, in 2001--2018 to 11.6\%, 6.4\%, and 2.0\% in 2023--2025. \emph{Trajectory tracking}, \emph{sliding mode control} (SMC), and quadrotor-related terms also gained relative prominence. \emph{Deep reinforcement learning} and \emph{virtual synchronous generator} appear among the more recent terms, indicating emerging connections with learning-based control and power-system applications, although their representation remains limited. By contrast, terms such as \emph{disturbance rejection}, \emph{robustness}, and \emph{simulation} declined in relative prominence in the temporal comparison. Overall, the results suggest increased attention to specific controller formulations, applications, and combinations of control methods, alongside a continuing focus on ADRC. Changes in keyword shares indicate changes in relative prominence; they do not necessarily imply changes in absolute publication counts or technical importance. Because author keywords are missing from 12.5\% of records, these patterns should also be interpreted in light of incomplete keyword metadata.

\begin{table*}[!t]
    \centering
    \caption{The 20 most frequent author keywords.}
    \label{tab:top_keywords}
    \setlength{\tabcolsep}{5pt}
    \resizebox{.5\textwidth}{!}{%
    \rowcolors{2}{white}{gray!10} 
    \begin{tabular}{lrr}
    \hline
    \textbf{Author Keyword} & \textbf{Docs} & \textbf{Corpus share (\%)} \\
    \hline
    active disturbance rejection control & 3,559 & 46.00 \\
    extended state observer & 830 & 10.73 \\
    linear active disturbance rejection control & 714 & 9.23 \\
    permanent magnet synchronous motor & 305 & 3.94 \\
    disturbance rejection & 300 & 3.88 \\
    sliding mode control & 191 & 2.47 \\
    robustness & 183 & 2.37 \\
    trajectory tracking & 178 & 2.30 \\
    pid control & 156 & 2.02 \\
    robust control & 146 & 1.89 \\
    quadrotor & 131 & 1.69 \\
    linear extended state observer & 112 & 1.45 \\
    attitude control & 108 & 1.40 \\
    parameter tuning & 107 & 1.38 \\
    adaptive control & 104 & 1.34 \\
    model predictive control & 98 & 1.27 \\
    decoupling control & 97 & 1.25 \\
    disturbance observer & 94 & 1.21 \\
    load frequency control & 93 & 1.20 \\
    stability & 90 & 1.16 \\
    \hline
    \end{tabular}
    }
    %
\end{table*}


\section{Discussion}
\label{sec:discussion}

The results provide a field-level view of ADRC research that complements existing technical reviews, which have generally focused on particular theoretical developments or application domains. Taken together, the publication, citation, collaboration, and thematic analyses suggest a field that has expanded substantially while retaining a recognizable control-engineering core. The value of this analysis lies not in evaluating individual control designs, but in showing how research activity, intellectual foundations, and application areas have developed in relation to one another.

The growth in publication output, particularly the large share of the corpus published during 2021--2025, indicates that ADRC continues to attract research attention. This expansion has occurred alongside a change in dissemination: journal articles have become more prevalent than conference papers in the most recent period, although conference publication remains substantial. These patterns are consistent with broader and more sustained research activity. They do not, on their own, demonstrate that the field has reached greater technical maturity, since document type cannot establish the quality of methods or the strength of their validation. Likewise, citation counts are highly concentrated and publications have had unequal periods in which to accumulate citations. The high visibility of foundational contributions by Han and Gao should therefore be understood as evidence of their central place in the corpus's citation structure, rather than as a direct measure of the relative quality of later work.

The geographic and collaboration results point to a field with a strong production center and a wider, though uneven, international network. China accounts for the largest share of publications, while the proportion of internationally co-authored papers varies considerably across countries and is relatively low for China. These findings distinguish research volume from international connectedness: countries with smaller publication counts can have a greater share of internationally co-authored work. The author and country networks identify existing connections and comparatively self-contained groups, which may help researchers locate potential collaborators. However, the network structure alone cannot establish the scientific value of a partnership or the degree to which separate groups exchange methods and results.

The intellectual and disciplinary maps show both concentration and breadth. Co-citation patterns place Han and Gao near a shared intellectual core, while the connected clusters include contributions from broader control theory and related areas. The co-cited publication sources similarly connect control-theory outlets with industrial electronics, power electronics, and energy-related venues. In parallel, the subject-area profile retains a strong engineering presence alongside substantial representation from computer science and mathematics. Together, these patterns suggest that ADRC research draws on shared methodological foundations while being developed and studied across several engineering and computational settings. This combination is relevant to understanding the field's reach: its development is visible not only in control-focused venues, but also in research addressing application problems in other domains.

The keyword trends add a temporal view of this relationship between methods and applications. Extended state observers remain a prominent methodological theme, while the increasing relative prevalence of linear ADRC, permanent magnet synchronous motors, model predictive control, trajectory tracking, and quadrotor-related terms indicates growing attention to specific controller formulations and application contexts. The appearance of terms such as deep reinforcement learning and virtual synchronous generator points to emerging connections with learning-based control and power-system applications, although these topics remain limited in the analyzed keyword data. These changes are best interpreted as shifts in the relative emphasis of author-assigned terms. They do not establish that a topic has increased in absolute output, that one method outperforms another, or that a method has transferred successfully between applications. Such questions require examination of the underlying studies and their analytical, simulation, and experimental validation.

The combined evidence is consistent with ADRC broadening from a foundational control topic into a research area represented across a wider range of applications and disciplinary settings. It provides context for Gao's earlier discussion of ADRC as a potential paradigm shift \cite{paradigm}. The bibliometric findings do not establish that such a shift has occurred, nor do they measure the extent of industrial adoption or changes in control performance. Rather, they identify patterns that can guide further technical inquiry: for example, focused reviews of emerging themes could assess the assumptions, validation practices, and application-specific limitations of the methods being studied. In this way, the present analysis supports subsequent evaluation of ADRC's technical impact without substituting publication metrics for that evaluation.

Several limitations bound these interpretations. The corpus contains English-language journal articles and conference papers indexed in Scopus, retrieved using the search strategy and subject-area filters described in Section~\ref{sec:methods}. It therefore does not represent all ADRC-related research, including work published in other languages, document types, or sources not indexed by Scopus; the broad search terms may also retrieve some records that are not primarily about ADRC. Citation counts are a snapshot of Scopus data collected on 27 April 2026, without fixed citation windows or field-normalized indicators, so comparisons across publication years and research areas require caution. Finally, author keywords are missing from 12.5\% of records, and metadata completeness does not guarantee metadata accuracy. Author-keyword trends, network structures, and entity-level rankings should accordingly be read as descriptions of the retrieved and processed corpus, not as complete representations of the field. These constraints do not prevent the study from mapping broad patterns, but they define the claims that can be drawn from the analysis.

\section{Conclusions}
\label{sec:conclusions}

This study mapped ADRC research through an integrated bibliometric and scientometric analysis of 7,737 English-language journal articles and conference papers indexed in Scopus over 2001--2025. 

In response to research question \textbf{RQ1}, the results show substantial growth in publication output, with approximately 55.4\% of the corpus published during 2021--2025. Citation patterns are strongly skewed, with a small number of highly cited publications accounting for a substantial share of accumulated citations; comparisons across publication years should therefore account for unequal citation exposure. The overall balance between journal articles and conference papers also conceals a temporal change: conference papers predominated in the formative period, whereas journal articles became the larger share in 2021--2025.

In response to \textbf{RQ2}, the rankings identify China as the principal contributor by country and show a strong concentration of leading institutions in China. Author productivity is distributed across a broad population of occasional contributors and a smaller core of prolific researchers. The citation analysis identifies Han's 2009 paper as the most highly cited document in the corpus, while Han and Gao are prominent in the cited-reference analysis. Publication-source rankings likewise distinguish output from citation impact, with sources such as \textit{IEEE Transactions on Industrial Electronics} receiving substantial citation attention. Together, these results identify prominent contributors and influential documents, references, and publication venues within the retrieved literature.

In response to \textbf{RQ3}, the collaboration analysis shows that ADRC research combines a large, predominantly domestic publication base with international partnerships. China contributes the largest absolute number of multi-country publications and has prominent links with the USA and the UK, while several smaller national research communities have higher proportions of internationally co-authored work. At the author level, the co-authorship network contains several distinct research groups, with prominent researchers connecting some groups and other clusters remaining comparatively self-contained. These patterns characterize collaboration within the analyzed corpus; they do not, on their own, establish the quality or influence of individual partnerships.

In response to \textbf{RQ4}, the author-keyword results identify extended state observers and linear ADRC as central methodological themes, alongside applications involving electrical drives, power and energy systems, aerial vehicles, and motion control. Temporal keyword comparisons indicate growing relative prominence for topics including LADRC, PMSM, MPC, trajectory tracking, and quadrotor control. The Scopus subject-area profile retains a strong engineering core while also representing computer science and mathematics; the relative share of energy research is higher in the most recent period. These results point to thematic and disciplinary diversification around a persistent control-engineering foundation.

Taken together, the temporal shift from conference-dominated output in 2001--2009 to journal-dominated output in 2021--2025, alongside the broad range of application areas, is consistent with ADRC research moving from foundational development toward wider application and consolidation. This evidence provides a basis for considering Gao's proposal that ADRC may contribute to a paradigm shift over a 20--30-year period~\cite{paradigm}. Bibliometric patterns alone, however, cannot establish that such a shift is complete or demonstrate changes in controller performance or industrial adoption. The interpretation of these findings is also bounded by Scopus coverage, the search restrictions, metadata quality, and network-construction choices. 

Future work could address these limitations through several targeted extensions. First, citation histories could be collected at multiple time points to compare publications using fixed citation windows and field-normalized impact indicators, reducing the effect of unequal citation exposure. Second, because funding metadata are missing for 49.2\% of records, funding patterns could be examined using validated supplementary sources or a clearly defined subset of records with sufficiently complete funding information. Third, the emerging themes identified in the keyword analysis, including deep reinforcement learning and virtual synchronous generators, warrant focused technical reviews to assess their methods, validation practices, and relationships to ADRC. Combining these extensions with broader database and language coverage would provide a more complete account of ADRC's development and help distinguish bibliometric growth from changes in technical maturity and practical adoption.

\appendix

\section*{Appendix -- Supplementary corpus data}
\label{sec:appendix}

The CSV file containing the bibliographic records and associated metadata for the corpus analyzed in this study is provided as supplementary material~\cite{ADRCcorpusOurDataset}. It includes the 7,737 publications retrieved from Scopus for the period 2001--2025. The supplementary material also includes the VOSviewer thesaurus file used to harmonize author names and keywords during network construction. Together, these files support transparency and reproducibility of the analyses reported in this paper.

\printcredits

\bibliographystyle{cas-model2-names}

\bibliography{references}



\end{document}